\documentclass[twocolumn,floatfix]{openjournal}

\usepackage{xcolor}
\usepackage{textgreek}
\usepackage[utf8]{inputenc}
\usepackage[english]{babel}
\usepackage{amsmath,amssymb}
\usepackage{hyperref}
\hypersetup{unicode, colorlinks=true, linkcolor=linkcolor, citecolor=linkcolor, filecolor=linkcolor, urlcolor=linkcolor}
\usepackage{color,colortbl}
\definecolor{linkcolor}{rgb}{0.0,0.3,0.5}
\definecolor{citecolor}{rgb}{0.7,0.1,0.0}
\DeclareGraphicsExtensions{.pdf,.png,.jpg}
\usepackage[normalem]{ulem}
\usepackage{orcidlink}
\usepackage{soul}
\usepackage{placeins}
\newcommand{\kmax}{k_{\max}}
\newcommand{\kmaxmat}{k_{\rm max}^{mm}}
\newcommand{\Mpci}{\,\mathrm{Mpc}^{-1}}
\newcommand{\Pmp}{P_{mP}}
\newcommand{\Ppp}{P_{PP}}
\newcommand{\Pmm}{P_{mm}}

\begin{document}
\title{The thermal pressure power spectrum in effective field theory: the 1-loop limit}

\author{Pietro Polenghi and David Alonso}
\email{polenghipietro00@gmail.com}
\affiliation{Department of Physics, University of Oxford, Denys Wilkinson Building, Keble Road, Oxford OX1 3RH, United Kingdom}

\begin{abstract}
  The thermal pressure of the intergalactic and intracluster gas traces the large-scale structure (LSS), although the relation between gas pressure and matter density suffers from the same complications as galaxies, diffuse gas density, and other biased LSS tracers. Effective Field Theory (EFT) has become a powerful way to describe the statistics of biased tracers. In this paper we study the extent to which EFT may be used to describe the large-scale clustering statistics of thermal gas pressure, focusing on the bias expansion at one-loop order of the matter--pressure and pressure--pressure power spectra in Eulerian space. Using the FLAMINGO hydrodynamical simulations, we show that a minimal implementation of the model, with a constant stochastic term in the pressure auto-spectrum, can reproduce both power spectra self-consistently with per-cent-level precision up to wavenumbers $k<\kmax\simeq0.25\Mpci$ at $z=0$, rising to $\kmax\simeq0.375\Mpci$ at $z=3$. Including a higher-derivative stochastic term in the pressure auto-spectrum extends this range to $\kmax\simeq0.375\Mpci$ and $0.40\Mpci$, respectively. We find no evidence that a stochastic component is needed to describe the matter--pressure cross-spectrum on the same scales. Perhaps more interestingly, we find that a simpler EFT expansion without the tidal operator, depending only on the matter overdensity and its derivatives, describes pressure statistics with comparable precision and range, up to $\kmax\simeq0.325\Mpci$ at $z=0$ and $0.475\Mpci$ at $z=3$, with better numerical stability, and provide theoretical arguments that support this result. Finally, we study the dependence of the linear, quadratic, and higher-derivative pressure bias on feedback and cosmology.
\end{abstract}


\maketitle

\section{Introduction}\label{sec:intro}
  The thermal Sunyaev--Zel'dovich (tSZ) effect \citep{SZ1972} measures the line-of-sight integral of the thermal electron pressure. The tSZ is a powerful LSS probe, with high sensitivity to certain cosmological parameters, such as the amplitude of matter fluctuations $\sigma_8$, as well as complex astrophysical phenomena, such as baryonic feedback \citep{KomatsuSeljak2002, Planck2015_XXII}. The tSZ is sensitive to the most massive structures in the Universe, and can be used to identify clusters of galaxies, constraining cosmology from their abundance \citep{Planck2015_XXIV}. The statistics of maps of the tSZ Compton-$y$ parameter (e.g. their one-point probability distribution and power spectra) have also been used directly in cosmological studies \citep{HillSherwin2013, Planck2015_XXII, Bolliet2018}. In recent years, the tSZ has also been used in cross-correlation with other LSS tracers, including galaxies \citep{Vikram2017, Pandey2019,1909.09102}, cosmic shear \citep{VanWaerbeke2014, Hojjati2017,Troster2022,2609.31774}, and diffuse X-ray maps \citep{Hurier2015, LaPosta2024}. Tomographic cross-correlations with galaxies may be used to study the evolution of the mean bias-weighted electron pressure $\langle bP_e\rangle$, which could be a sensitive and robust probe of cosmology at late times and feedback at high redshifts \citep{Vikram2017, Pandey2019, 1909.09102, 2006.14650, Yan2021, Maleubre2026}. Weak lensing cross-correlations have also been shown to be powerful probes of late-time structure growth, posing a potential challenge to the value of $\sigma_8$ favoured by primary CMB anisotropies \citep{HillSpergel2014,Troster2022,2609.31774}.

  Physical models to interpret tSZ measurements have traditionally fallen into two categories. On the one hand are halo model-based approaches, in which one parametrises the pressure profile of haloes as a function of their mass, and all LSS correlators can then be predicted from the calibrated halo mass function and halo bias \citep{KomatsuSeljak2002,2005.00009}. A drawback of this approach is its potential lack of predictive power: depending on the number of physical constraints imposed when designing the pressure profile (e.g. self-similarity, hydrostatic equilibrium, polytropic relation with the density profile), halo model predictions may only allow one to constrain the free parameters of the profile, losing much of the cosmological information \citep{Planck2015_XXIV, Bolliet2018, 1909.09102}. In addition to this, the halo model is only accurate at the $\sim10$--$20\%$ level, particularly on scales straddling the one-halo and two-halo-dominated regimes, although frameworks have been recently developed to ameliorate these shortcomings \citep{MeadVerde2021, Asgari2023,2607.09571}. On the other hand are hydrodynamical simulations, in which gas and dark matter are evolved in concert, accounting for the impact of pressure in the clustering of gas, as well as radiative processes leading to gas cooling, galaxy formation, and feedback. This approach ensures that all physical constraints are considered in thermal pressure predictions, and does away with most of the approximations employed by the traditional halo model (e.g. the impact of non-linearity, profile stochasticity or spherical symmetry). However, predictions are highly computationally expensive to produce, and depend on a number of parameters governing sub-grid physics that may have an unpredictable impact on pressure statistics in different regimes \citep{McCarthy2017, vanDaalen2020, Schaye2023}. In addition to these, baryonification-like approaches have been developed, combining the flexibility of phenomenological parametrisations with the accuracy of simulations at predicting non-linear gravitational collapse \citep{2406.01672,2611.21733}. Given the central role that pressure plays in the clustering of baryons, an alternative approach, based on a perturbative description of the baryon fluid at the fundamental level, could provide a powerful avenue to understand the roles that cosmological structure formation and complex astrophysics play in tSZ-based observables. This could allow us to identify the regimes where tSZ may be turned into a robust cosmological probe, and those where it may be used to study feedback and galaxy formation. The goal of this paper is to perform a preliminary exploration of this avenue, by employing a simple parametrisation based on the Effective Field Theory of LSS \citep[EFTofLSS,][]{Baumann2012, Carrasco2012} to describe the power spectrum of pressure fluctuations.

  On large scales, any tracer of the matter field can be described by a perturbative bias expansion \citep{McDonald2009, Desjacques2018}, embedded in EFTofLSS. In the simplest implementation of this framework, the tracer in question is described at the field level, in Eulerian space, as a perturbative expansion in terms of ``operators'' (i.e. combinations of matter-based fields, crucially second and higher derivatives of the Newtonian gravitational potential), weighted by free ``bias'' coefficients. These coefficients should be independent of wavenumber $k$, but may depend on redshift and choice of cosmological parameters. At any perturbative loop order, this description is well-behaved up to some breakdown scale. Below this breakdown scale, the coefficients are physical, scale-independent quantities, whereas above it the coefficients drift as they attempt to describe higher-order effects, and the expansion starts to fail. Two key problems must therefore be tackled in EFT analyses: defining the set of operators that must be included in the expansion (including all relevant counter-terms), and determining its breakdown scale at any given perturbative order.

  The aim of this paper is (for the first time, to our knowledge) to explore the possibility of describing thermal pressure power spectra through EFT. As a first, exploratory step, we focus on a simple Eulerian-space, one-loop EFT bias expansion, and only attempt to describe the pressure--pressure and pressure--matter power spectra ($\Ppp(k)$ and $\Pmp(k)$, respectively). To do so, we will compare the EFT predictions with measurements of these power spectra in the FLAMINGO simulations \citep{Schaye2023,Kugel2023}. More specifically, our goals are:
  \begin{enumerate}
    \item To determine the set of EFT operators needed to describe pressure power spectra.
    \item To quantify the range of scales over which a one-loop parametrisation can provide a self-consistent description of pressure power spectra.
    \item To characterise the dependence of the recovered EFT bias parameters on cosmology and baryonic feedback.
  \end{enumerate}
  Studying $\Ppp(k)$ and $\Pmp(k)$ jointly has a key advantage in addressing these goals, as the model must be able to describe both spectra with no additional free bias parameters.

  The idea of using EFT to describe the statistics of cosmic gas is not new: \citet{Lewandowski2015,Braganca2021} used a two-fluid approach to build an EFT description of the baryon overdensity, and previous work by \citet{ShojiKomatsu2009} followed a similar approach in the context of standard perturbation theory. Recently, these ideas have again come to the fore in the quest to describe the large-scale statistics of fast radio bursts (FRBs) as tracers of the hot ionised gas \citep{2608.03235,2611.18512,2611.31069}. Our work differs from these in the tracer explored (pressure is temperature-weighted and dominated by massive haloes), and in the specific metrics used to quantify the self-consistency of the EFT parametrisation.

  This paper is structured as follows. Section \ref{sec:model} introduces the EFT bias expansion and its application to thermal pressure. The criteria used to determine the breakdown scale of the 1-loop EFT model, and the simulation data used in our analysis are presented in Section \ref{sec:meth}. We validate and determine the breakdown scale of the EFT parametrisation in Section \ref{sec:results}, and study the dependence of the EFT parameters on cosmology and baryonic feedback. Section \ref{sec:concl} summarises our conclusions and potential future work.

  Throughout, wavenumbers are in units of comoving $\Mpci$ (not $h\Mpci$). For example, for the FLAMINGO fiducial cosmology, $0.25\Mpci=0.37\,h\Mpci$. At times we will also adopt Einstein's index notation, where repeated indices are implicitly summed over.

\section{EFT bias expansions}\label{sec:model}
  \subsection{The general 1-loop EFT expansion}\label{ssec:model.eft}
    We describe a large-scale structure field $f(\mathbf{x})$ by an EFT expansion
    \begin{equation}
      f(\mathbf{x})=\sum_i b^f_i\,\mathcal{O}_i(\mathbf{x}),
      \label{eq:expansion}
    \end{equation}
    where $\mathcal{O}_i$ are operators built from the matter field and $b^f_i$ are scale-independent coefficients. The cross-spectrum of any two such fields is then
    \begin{equation}
      P_{fg}(k)=\sum_{ij}b^f_i\,b^g_j\,P_{ij}(k),
      \label{eq:pfg_general}
    \end{equation}
    where the power spectrum templates $P_{ij}(k)$ are defined as
    \begin{equation}
      \langle\mathcal{O}_i(\mathbf{k})\,\mathcal{O}^*_j(\mathbf{k}')\rangle\equiv(2\pi)^3\delta^D(\mathbf{k}-\mathbf{k}')\,P_{ij}(k),
      \label{eq:templates}
    \end{equation}
    so that all scale dependence is carried by the templates. In Eulerian perturbation theory, to one-loop order,
    \begin{equation}
      f=b^f_1\delta+\tfrac12 b^f_2\delta^2+\tfrac12 b^f_{s^2} s^2+\tfrac12 b^f_{\nabla^2}R_*^2\nabla^2\delta+\epsilon_f ,
      \label{eq:bias}
    \end{equation}
    where $\delta$ is the matter overdensity, $s^2$ the quadratic tidal scalar and $\epsilon_f$ is a stochastic field uncorrelated with $\delta$ at leading order. This specific list of operators is determined from general fundamental principles. On sufficiently large scales (e.g. larger than the Lagrangian size of the proto-haloes in which the LSS tracers reside), the evolution is governed by gravity, and must therefore be described by second derivatives of the gravitational potential $t_{ij}\equiv\partial_i\partial_j\phi$. The only scalar operators at second order in $t_{ij}$ are (up to an arbitrary normalisation constant): $\delta\equiv t_{ii}$, $\delta^2$, and $s^2\equiv s^{ij}s_{ij}$, where $s_{ij}\equiv t_{ij}-\delta^K_{ij}t_{kk}/3$ is the traceless tidal tensor. Furthermore, the non-local (higher-derivative) operator $R_*^2\nabla^2\delta$ allows us to include the leading contribution from non-local effects on proto-halo scales $\sim R_*$, while the stochastic term accounts for non-gravitational physics within proto-haloes, and uncorrelated with the large-scale density fluctuations.

    Substituting Eq. \ref{eq:bias} into Eq.~\eqref{eq:pfg_general}:
    \begin{align}
      P_{fg}(k)={}&b^f_1b^g_1P_{\delta,\delta}+\tfrac12\big(b^f_1b^g_2+b^f_2b^g_1\big)P_{\delta,\delta^2}\nonumber\\
      &+\tfrac12\big(b^f_1b^g_{s^2}+b^f_{s^2}b^g_1\big)P_{\delta,s^2}+\tfrac14b^f_2b^g_2P_{\delta^2,\delta^2}\nonumber\\
      &+\tfrac14\big(b^f_2b^g_{s^2}+b^f_{s^2}b^g_2\big)P_{\delta^2,s^2}+\tfrac14b^f_{s^2}b^g_{s^2}P_{s^2,s^2}\nonumber\\
      &+\tfrac12\big(b^f_1b^g_{\nabla^2}+b^f_{\nabla^2}b^g_1\big)P_{\delta,\nabla^2\delta}+N_{fg},
      \label{eq:pfg}
    \end{align}
    with $N_{fg}$ defined analogously to Eq.~\eqref{eq:templates}, $\langle\epsilon_f(\mathbf{k})\,\epsilon^*_g(\mathbf{k}')\rangle\equiv(2\pi)^3\delta^D(\mathbf{k}-\mathbf{k}')\,N_{fg}$, and all templates evaluated at one loop in standard perturbation theory. For brevity, in what follows, we will use the shorthand $T_{11}\equiv P_{\delta,\delta}$, $T_{12}\equiv P_{\delta,\delta^2}$, $T_{1s}\equiv P_{\delta,s^2}$, $T_{22}\equiv P_{\delta^2,\delta^2}$, $T_{2s}\equiv P_{\delta^2,s^2}$, $T_{ss}\equiv P_{s^2,s^2}$ and $T_{1\nabla}\equiv P_{\delta,\nabla^2\delta}$.

    The EFT power spectrum templates present in Eq. \ref{eq:pfg} are computed with the Eulerian perturbation theory module of the Core Cosmology Library  \citep[CCL,][]{Chisari2019}, based on FAST-PT \citep{McEwen2016, Fang2017}. $T_{11}$ is the one-loop matter power spectrum. For the derivative term we use $T_{1\nabla}\equiv\tfrac12(k/k_*)^2P_{\rm lin}$, where $P_{\rm lin}(k)$ is the linear matter power spectrum. As the characteristic scale $R_*\equiv1/k_*$ we use $R_*=1\,{\rm Mpc}$, corresponding to the approximate size of $M\sim10^{14}\,M_\odot$ haloes that dominate the tSZ signal. This choice only fixes the normalisation of the higher-derivative terms: the physical size of the region that sources them is absorbed into their coefficients, which, with $k_*=1\Mpci$, have the same units as $b_1$. The literal correlator defined by Eq.~\eqref{eq:templates} is $\langle\delta^*\,R^2_*\nabla^2\delta\rangle\propto-(k/k_*)^2P_{\rm lin}$, and the factor $-\tfrac12$ is absorbed into $b_{\nabla^2}$. The matter auto-spectrum also contains a counterterm, $\Pmm = T_{11} - 2c_s^2 (k/k_*)^2 P_{\rm lin} = T_{11} - 4c_s^2T_{1\nabla}$. In each spectrum it is degenerate with the $b_{\nabla^2}$ term, but takes different values, so it is only approximately absorbed when $b_{\nabla^2}$ is shared. In Section~\ref{sssec:results.break.modvar} we check the effect of this by fitting $c_s^2$ to $\Pmm$ alone at each redshift, and then replacing $T_{11}\to T_{11}-4c_s^2T_{1\nabla}$ in every appearance of $T_{11}$ in Eqs.~\eqref{eq:pmp} and \eqref{eq:ppp}. This leaves the final breakdown scales reported in Section~\ref{sec:results} unchanged. 

  \subsection{An EFT expansion for gas pressure}\label{ssec:model.pressure}
    Recent work by \citet{2608.03235,2611.18512,2611.31069} has shown that an EFT approach including the suite of 1-loop operators described in the previous section ($\{\delta,\,\delta^2,\,s^2,\,\nabla^2\delta,\,\epsilon_f\}$) can be used to describe the statistics of baryons and diffuse hot gas. In fact, it is possible to argue that a smaller subset of operators ($\{\delta,\nabla^2\delta,\epsilon_f\}$) may be sufficient in this regard \citep{2611.31069}. Is the same true for thermal gas pressure?
  
    To answer this question, we can start by examining the fluid equations governing the evolution of the cosmic baryon component. Since baryons have temperature (and hence internal energy and pressure), these are the first three moments of the Boltzmann equation:
    \begin{align}\label{eq:cont_eq}
      &\frac{D\rho_g}{Dt}=-\rho_g\,(\nabla\cdot{\bf v})\\\label{eq:euler_eq}
      &\frac{Dv_i}{Dt}=-\partial_i\phi-\rho_g^{-1}\partial_iP+\rho_g^{-1}\partial_j\sigma_{ij}\\\label{eq:energy_eq}
      &\frac{DP}{Dt}=-\gamma\,P\,(\nabla\cdot{\bf v})+\tfrac{2}{3}({\cal D}+{\cal H}+\Gamma-\Lambda).
    \end{align}
    Here, $\rho_g$ and $v_i$ are the gas density and velocity, respectively. The gas pressure is $P\equiv\rho_g\langle w^2\rangle/3$, where ${\bf w}$ are the local microscopic velocities, and $\sigma_{ij}\equiv\rho_g\langle w_iw_j\rangle-\delta^K_{ij}P$ is the anisotropic stress tensor. ${\cal D}$, ${\cal H}$, $\Gamma$, and $\Lambda$ represent viscous dissipation, heat conduction, radiative heating, and radiative cooling, respectively. Finally $D/Dt\equiv\partial_t+v_i\partial_i$ denotes the derivative along the Lagrangian fluid path, and $\gamma$ is the adiabatic index of the gas (e.g. $\gamma=5/3$ for monatomic ionised gas). Anisotropic stress, viscous dissipation, and heat transport are typically ignored in cosmological settings \citep{astro-ph/0111367}. The balance between radiative heating and cooling is vital for star and galaxy formation, and thus to the details of stellar and AGN feedback. Functionally, heating processes are typically proportional to the gas density, $\Gamma\propto\rho_g$, while collisional cooling processes scale as $\Lambda\propto\rho_g^2$. In the environment of hot clusters, which dominate the tSZ signal, we may ignore heating and cooling. In that limit, dividing the continuity equation (Eq. \ref{eq:cont_eq}) and the energy equation (Eq. \ref{eq:energy_eq}, which we have written in terms of pressure), we obtain:
    \begin{equation}
      \left.\frac{dP}{d\rho_g}\right|_{\cal L}=\gamma\frac{P}{\rho_g},
    \end{equation}
    where the subscript ${\cal L}$ is a reminder that all derivatives are taken along Lagrangian paths. We can then integrate this to find the familiar polytropic relation characteristic of adiabatic expansion: $P_{\cal L}\propto\rho_{g,{\cal L}}^\gamma$. Under this approximation pressure is thus a non-linear transformation of the gas density along the fluid trajectories. Smoothing over a large scale, where it may be expanded perturbatively, then leads to additional counter-terms that could involve the density field, and its higher spatial derivatives, as well as stochastic contributions. The inclusion of heating and cooling would alter the specific perturbative relation between pressure and density, but not its operator set. Thus, if the EFT operators $\{\delta,\nabla^2\delta,\epsilon_f\}$ can describe $\rho_g$, they (and their higher-order versions) should also be able to describe $P$ relatively well. Accounting for non-thermal pressure, as well as the dependence of the non-linear relation above on the Lagrangian trajectories may lead to additional, but likely subdominant, terms (e.g. dependence on the tidal field $s_{ij}$, or further stochastic contributions). In all, however, the general bias expansion described in the previous section should be in principle applicable to the description of fluctuations in the thermal gas pressure.

    We thus apply the formalism described in the previous section to the thermal electron pressure anisotropy $f=\Delta P_e\equiv P_e-\bar{P}_e$. For brevity, we will write $b_i\equiv b^{P}_i$. Since the operators are dimensionless, the $b_i$ take the same units as $P_e \,(\text{eV\, cm}^{-3})$. In fact, with this notation $b_1$ is equivalent to the bias-weighted mean pressure $\langle bP_e\rangle$ commonly used in the literature \citep{Vikram2017,Pandey2019,1909.09102,2006.14650,2603.04269,2605.11083}. The matter field is the special case $b_1^m =1$, and $b_2^m=b_{s^2}^m = 0$. Thus, Eq.~\eqref{eq:pfg} gives, for the cross and auto spectra
    \begin{align}\nonumber
      \Pmp(k) =&\, b_1 T_{11}(k) + \tfrac12 b_2 T_{12}(k) + \tfrac12 b_{s^2} T_{1s}(k) + \\
      &\,\tfrac12 b_{\nabla^2} T_{1\nabla}(k) + N_{mP}(k) , \label{eq:pmp}\\\nonumber
      \Ppp(k) =&\, b_1^2 T_{11}(k) + b_1 b_2 T_{12}(k) + b_1 b_{s^2} T_{1s}(k) +\\\nonumber
      &\,\tfrac14 b_2^2 T_{22}(k) + \tfrac12 b_2 b_{s^2} T_{2s}(k)+\tfrac14 b_{s^2}^2 T_{ss}(k)+\\
      &\,b_1 b_{\nabla^2} T_{1\nabla}(k) + N_{PP}(k) . \label{eq:ppp}
    \end{align}
    Other than the stochastic terms ($N_{mP}$ and $N_{PP}$), the same four coefficients $\{b_1,\,b_2,\,b_{s^2},\,b_{\nabla^2}\}$ enter both spectra. This is not an additional assumption of the joint fit: Eqs.~\eqref{eq:pmp} and \eqref{eq:ppp} both follow from the single expansion of Eq.~\eqref{eq:bias}, so a valid expansion must describe them with one set of coefficients. Nor is it an assumption that the coefficients are constant: they multiply operators, and all scale dependence is carried by the templates, Eq.~\eqref{eq:templates}. Further scale dependence enters only through higher-derivative operators, each power of $k^2$ suppressed by the square of the size of the region that sources the tracer (with the normalisation of Section~\ref{ssec:model.eft}, this size is absorbed into the coefficients of these terms). Once these terms become relevant, a fit with constant coefficients can absorb them only by changing its coefficients as $\kmax$ grows. Within its range of validity the model must therefore satisfy two constraints: (a) one set of coefficients describes both $\Pmp$ and $\Ppp$, and (b) the fitted coefficients must not depend on $\kmax$. We define the breakdown scale as the largest $\kmax$ at which both constraints are still satisfied, quantifying this failure as described in Section \ref{ssec:meth.break}. 

  \subsection{Model variations}\label{ssec:model.var}
    We will consider different versions of the general EFT expansion introduced in the previous section:
    \begin{enumerate}
      \item {\bf Model A} will set the stochastic term of the matter--pressure cross-spectrum to zero, $N_{mP}=0$. This may be justified on dimensional grounds: mass and momentum conservation require the stochastic component of the matter field to scale like $N_{mm}\propto {\cal O}(k^4)$ on large scales \citep{Peebles1980}. While the pressure auto-correlation may have a white stochastic component $N_{PP}\sim{\rm const.}$, the cross-spectrum is bound by the Cauchy-Schwarz inequality $|N_{mP}|\leq(N_{mm}N_{PP})^{1/2}\sim{\cal O}(k^2)$, and therefore an exactly constant $N_{mP}$ is in principle forbidden. Within this model, we will consider two further variations: in {\bf Model A1}, the stochastic term for the auto-correlation is simply a constant $N_{PP}=N_{PP}^{(0)}$, while {\bf Model A2} will allow for an additional non-local stochastic component proportional to $k^2$ (i.e. $N_{PP}=N_{PP}^{(0)}+N_{PP}^{(2)}(k/k_*)^2$). Model A is thus described by the four bias parameters $\{b_1,\,b_2,\,b_{s^2},\,b_{\nabla^2}\}$, in addition to $N_{PP}^{(0)}$ (in Model A1 and Model A2), and $N_{PP}^{(2)}$ (in Model A2).
      \item {\bf Model B} allows for a non-zero (but constant) stochastic component in both the auto-spectrum $N_{PP}=N_{PP}^{(0)}$ and the cross-spectrum, $N_{mP}$. This model has the same number of parameters as Model A2 (6, $\{b_1,\,b_2,\,b_{s^2},\,b_{\nabla^2},\,N_{PP}^{(0)},\,N_{mP}^{(0)}\}$), while allowing us to test for the forbidden $N^{(0)}_{mP}$ contribution.
      \item {\bf Model C} treats the stochastic noise components as Model A2 (i.e. setting $N_{mP}=0$ and allowing for a scale-dependent component in $N_{PP}$), while exploring the possibility of reducing the size of the operator basis needed to describe pressure statistics. Specifically, we consider the possibility of setting the tidal component $b_{s^2}$ to zero. As shown in recent work by \cite{2611.31069}, the diffuse baryon overdensity may be well described by a reduced set of two EFT operators, involving only the matter overdensity, its higher-order derivatives, and stochasticity, $\sim\{\delta,\,\nabla^2\delta,\,\epsilon\}$. As discussed in Section \ref{ssec:model.pressure}, in the polytropic regime pressure may remain dependent solely on the local value of the gas density, without introducing additional EFT operators beyond higher powers of $\delta$ or its derivatives. Model C is thus described by the set of 5 parameters $\{b_1,\,b_2,\,b_{\nabla^2},\,N_{PP}^{(0)},\,N_{PP}^{(2)}\}$.
    \end{enumerate}
    It is worth emphasising the importance of considering the scale-dependent stochastic term $N_{PP}^{(2)}$. It is of the same order in the derivative expansion as $b_{\nabla^2}$ \citep{Perko2016, Desjacques2018}, and thus keeping the latter but not the former is not necessarily a well-motivated truncation, unless these terms happen to be small. Each additional power of $k^2$ is suppressed by the square of the size of the region that sources the stochasticity. For compact tracers, such as galaxies, this size may be relatively small, and the corresponding $N^{(2)}_{gg}$ term can often be neglected \citep{2101.12187}. For pressure, however, the extent of the hot gas may be much larger ($\sim1\,{\rm Mpc}$), and thus these terms can be more relevant. Testing this on the FLAMINGO data in Section \ref{ssec:results.models}, we will show that, while we find no evidence of a stochastic component in $\Pmp(k)$ within the range of validity of the model (neither constant, nor scale-dependent), including $N_{PP}^{(2)}$ in addition to $N_{PP}^{(0)}$ increases the quality of the fit and the model's validity on smaller scales.
 
    In addition to the models listed above, in Section \ref{sssec:results.break.modvar} we will also explore the impact of including a purely scale-dependent stochastic bias term to the matter--pressure power spectrum (i.e. $N_{mP}=N_{mP}^{(2)}(k/k_*)^2$), which is allowed by the arguments presented above.

\section{Data and methods}\label{sec:meth}
  \subsection{FLAMINGO}\label{ssec:meth.flam}
    To test the validity of the 1-loop EFT approach to describe thermal pressure power spectra we use the FLAMINGO suite of simulations \citep{Schaye2023, Kugel2023}, run with SWIFT \citep{Schaller2024}. Our main results use the fiducial 1\,Gpc box at intermediate resolution (L1\_m9), in a flat $\Lambda$CDM cosmology with $h=0.681$, $\Omega_m=0.306$, $\Omega_b=0.0486$, $n_s=0.967$ and $\sigma_8=0.807$. To test the sensitivity to AGN feedback we repeat the analysis for the two most extreme gas-fraction variants, fgas$+2\sigma$ and fgas$-8\sigma$, whose subgrid feedback was recalibrated to cluster gas fractions shifted by $+2$ and $-8$ times the observational uncertainty \citep{Kugel2023}. All runs share their initial conditions. We use the snapshots at $z=0,\,0.5,\,1,\,1.5,\,2,\,2.5,$ and 3. In section \ref{ssec:results.univ} we will also use other FLAMINGO simulations to study the dependence of the EFT bias parameters on feedback and cosmology.

  \subsection{Power spectra}\label{ssec:meth.pk}
    The auto- and cross-spectra of the total matter density and the electron pressure of the FLAMINGO simulations were computed on the fly \citep{Schaller2025, FLAMINGOdata}, after shot-noise subtraction. The fields are assigned to a $256^3$ grid with a triangular-shaped-cloud scheme, whose window is compensated in Fourier space \citep{Jing2005}. It is worth noting that the pressure power spectra provided with the FLAMINGO data release correspond to \emph{comoving} pressure, and must be adjusted by a factor $(1+z)^3$ for each pressure component to compare them with the physical pressure measurements commonly presented in the literature.  Power spectra are computed on this native grid up to $k_{\rm nat}=90k_F=0.5655\Mpci$, with $k_F=2\pi/L$, in bins of width $k_F$. Beyond this scale, power spectra are measured on boxes folded by factors of $4^n$ \citep{Colombi2009}, with bins $4^nk_F$ wide. Folding retains only the modes whose wavevector components are multiples of $4^nk_F$, so these bins contain $64^n$ times fewer modes than the full box (Appendix~\ref{app:modes}). Since we do not expect the 1-loop EFT approach to be valid on small scales, and to avoid potential artifacts associated with discontinuities across $k_{\rm nat}$, all fits presented here were performed considering modes in the range $0.01\le k\le\kmax$ with $\kmax\le0.55\Mpci$, i.e.\ unfolded bins only. The exceptions are the matter control scale (Section~\ref{sssec:meth.break.tests}) and the extended model of Section~\ref{sssec:results.break.modvar}, for which we extend the range to $\kmax\le0.80\Mpci$, using the exact mode counts of Appendix~\ref{app:modes}. As we show in Appendix \ref{app:modes}, the smooth EFT models used here may be safely compared with the FLAMINGO power spectra on smaller scales, as long as the number of modes in each bin is correctly calculated when estimating the power spectrum uncertainties. Otherwise, these modes are not needed for our purposes, since the 1-loop EFT breaks down before reaching $k_{\rm nat}$.
    
  \subsection{Fitting procedure}\label{ssec:meth.fit}
    To fit the EFT parameters against the FLAMINGO power spectra, we minimise the $\chi^2$ goodness-of-fit statistic, given by
    \begin{equation}
      \chi^2=\sum_{k\le\kmax}\mathbf{r}_k^{\rm T}\mathsf{C}_k^{-1}\mathbf{r}_k ,\label{eq:chi2}
    \end{equation}
    where $\mathbf{r}_k$ contains the residuals of the relevant power spectra ($\Pmp$, $\Ppp$, or both) with respect to the EFT prediction in each $k$ bin, and $\mathsf{C}_k$ is their covariance matrix. For simplicity (and in the absence of an exact non-Gaussian covariance), we assume a Gaussian covariance model. For the power spectra of four fields $a$, $b$, $c$, and $d$, this implies:
    \begin{equation}
      \mathrm{Cov}(\hat P_{ab}(k),\hat P_{cd}(k))=\frac{P_{ac}(k)P_{bd}(k)+P_{ad}(k)P_{bc}(k)}{N_k},\label{eq:cov}
    \end{equation}
    and different $k$ bins are assumed to be uncorrelated with one another. For the unfolded modes used here, we compute the number of modes $N_k$ in each bin by exact lattice counting on the grid it was measured on.  All power spectra entering these expressions are measured directly from the simulation. It is important to account for the correlation between $\Pmp$ and $\Ppp$ when fitting both power spectra. In the range of scales and redshifts used here, the correlation coefficient between both fields $r\equiv \Pmp/\sqrt{\Pmm\Ppp}$ ranges from 0.5 to 0.95, and is larger than 0.7 at $z=0$. We can compare the Gaussian covariance in Eq. \ref{eq:cov} with the bin-to-bin scatter of the measured power spectra. The latter is between 2\% and 26\% larger than the Gaussian errors. Inflating the uncertainties by these factors leaves the breakdown scales of Model C reported in Section~\ref{ssec:results.break} unchanged at $z\leq1.5$, and moves them outwards at $z\geq2$, by $0.025$--$0.075\Mpci$ (to the end of our $\kmax$ range at $z=3$). The Gaussian errors are therefore conservative, and the breakdown scales at $z\geq2$ should be regarded as lower limits.
    
    It is worth noting that, since $\Ppp$ is quadratic in some of the bias parameters, $\chi^2$ can have several local minima. To account for this, we start each fit from eight random initial points. We repeat the fits for modes in the range $0.01<k<\kmax$, varying $\kmax$ from 0.10 to $0.55\Mpci$ in steps of $0.025\Mpci$.

  \subsection{Determining the breakdown scale}\label{ssec:meth.break}
    \subsubsection{Breakdown diagnostics}\label{sssec:meth.break.tests}
      One of the main aims of this work is to establish the validity of the 1-loop EFT expansion to describe thermal pressure power spectra, and the scales where it provides reliable, physically consistent predictions. Although this validity could be quantified in terms of the $\chi^2$ statistic used to fit the model (e.g. comparing the deviation of the measured $\chi^2$ from the number of degrees of freedom $\nu$ against the expected standard deviation of $\sqrt{2\nu}$ for $\chi^2$-distributed data), this turns out to be a poor test on its own for several reasons. First, the model is flexible enough to keep fitting the data with acceptable $\chi^2$ beyond scales where the model becomes inconsistent (e.g. by adapting the model parameters as a function of $k_{\rm max}$ to compensate for missing higher-order terms). Secondly, the estimated $\chi^2$ depends on the validity of the estimated covariance. The Gaussian covariance model used here is known to be a poor approximation for late-time large-scale structure fields, and it is in any case sensitive to the procedure used to estimate the effective number of modes in a given bin $N_k$. As discussed in Appendix \ref{app:modes}, doing so for ``folded'' scales is non-trivial. In turn, on large scales ($k\lesssim0.05\Mpci$), the initial conditions of the FLAMINGO simulations were generated with fixed amplitudes to reduce the impact of cosmic variance. Our covariance matrix is therefore likely overestimated there. For these reasons, in addition to quantifying the goodness of fit via the $\chi^2$ statistic, we perform three further tests to quantify the physical sanity of the model.

      \begin{enumerate}
        \item {\bf Consistency.} The pressure--pressure and matter--pressure spectra must be described by the same set of bias parameters, $\{b_1,\,b_2,\,b_{s^2},\,b_{\nabla^2}\}$ ($\{b_1,\,b_2,\,b_{\nabla^2}\}$ in Model C). To test this we fit the joint set of power spectra ${\bf d}\equiv\{\Ppp(k),\,\Pmp(k)\}$, first using a shared set of bias parameters, and secondly assuming distinct bias parameters for each spectrum. Since the model with shared parameters is a nested version of the separate-bias model, the difference in the $\chi^2$ between both fits $\Delta\chi^2\equiv\chi^2_{\rm shared}-\chi^2_{\rm separate}$ should follow a $\chi^2$ distribution with four degrees of freedom (three for Model C) \citep{Wilks1938}. This is equivalent to testing if the two sets of bias parameters agree, fully accounting for the impact of correlated uncertainties. We define the breakdown scale as the last $\kmax$ before the first one at which the probability to exceed (``$p$-value'') of $\Delta\chi^2$ falls below 0.01, provided that the $p$-value at the following $\kmax$ is also below 0.05. The second condition prevents a single low $p$-value, which can occur by chance among the many values of $\kmax$ tested, from triggering a breakdown.
        \item {\bf Running.} At any given loop order, the EFT parameters must be scale-independent. A variation in any of the parameters as a function of the $\kmax$ used in the fit denotes a breakdown of the model, where the parameters are forced to fit for the effect of higher-order terms. In practice we apply this test only to $b_1$, which is measured with $\sim1$--$2\%$ precision. The higher-order coefficients are strongly degenerate: in Model A2, $b_2$, $b_{s^2}$ and $b_{\nabla^2}$ are often $\sim90\%$ (anti-)correlated, and $\chi^2$ often has two minima in the $(b_2,\,b_{s^2})$ plane, while in Model C a second minimum appears along the $b_2$--$b_{\nabla^2}$ degeneracy at large $\kmax$. In mocks in which the model is exact, the running statistic of these coefficients therefore has a broad, non-Gaussian distribution, and the thresholds calibrated on them are large and depend strongly on the reference scale. Moreover, $b_{\nabla^2}$ absorbs the matter counterterm (Section~\ref{ssec:model.eft}), which itself runs with $\kmax$ at low redshift. For $b_1$ we define the statistic
        \begin{equation}\label{eq:S}
          S(\kmax)\equiv\frac{b_1(\kmax)-b_1(k_{\rm ref})}{\sqrt{\sigma^2_{b_1}(k_{\rm ref})-\sigma^2_{b_1}(\kmax)}},
        \end{equation}
        where $b_1(k)$ and $\sigma_{b_1}(k)$ are the best-fit and standard deviation of $b_1$ using wavenumbers smaller than $k$, and $k_{\rm ref}$ is a reference scale which we set to $k_{\rm ref}=0.15\Mpci$. The denominator of Eq. \ref{eq:S} is the standard deviation of the difference between two values of an efficient estimator applied to two datasets, one of which contains the other one \citep{Hausman1978}. It is real only if the uncertainty decreases as $\kmax$ grows, $\sigma_{b_1}(\kmax)<\sigma_{b_1}(k_{\rm ref})$. Where the linearised uncertainty does not decrease, the nested-estimator formula does not apply and we set $S=0$, so that such a $\kmax$ cannot trigger a breakdown; the mock calibration of Section~\ref{sssec:meth.break.calib} uses the same convention. We define the breakdown scale as the last $\kmax$ before the first two consecutive values of $\kmax$ at which $|S(\kmax)|$ exceeds a threshold $S_{\rm thr}$, calibrated as described in the next section. For sanity, we will also compare the corresponding value of $b_1$ with the large scale estimate $b_1=\lim_{k\rightarrow 0}\Pmp(k)/\Pmm(k)$, obtained by fitting this power spectrum ratio as $b_1+Ck^2$ in the range $0.01\leq k\leq0.05\Mpci$ \citep{2309.16323}.
        \item {\bf Prediction.} An alternative way to test for the scale-independence of the EFT parameters is to quantify their ability to predict the value of $\Ppp$ and $\Pmp$ beyond the scale range used to determine them. We thus fit both spectra jointly up to a scale $k_1$, and use the fitted EFT model to predict the value of both spectra over the range $k_1<k\leq k_1+0.1\Mpci$. We then compute the $\chi^2$ of the predicted data points, including the propagated uncertainty of the fitted coefficients in the covariance. The breakdown scale is then the upper end, $k_1+0.1\Mpci$, of the last window before the first one in which the $\chi^2$ has a $p$-value $p<0.01$, provided that the following window also has $p<0.05$ (as for the consistency test). The thresholds on $p$ used here are calibrated as described in the next section.
      \end{enumerate}

      We will compare the breakdown scale found for pressure statistics using these criteria, against two other reference scales, each of which answers a separate question. The first one is the non-linear scale $k_{\rm NL}$, defined by $k_{\rm NL}^3P_{\rm lin}(k_{\rm NL})/(2\pi^2)\equiv1$. The second reference scale is the scale at which 1-loop EFT predictions fail in the case of the matter power spectrum, $\kmaxmat$. We estimate $\kmaxmat$ by fitting $\Pmm=T_{11}-4c_s^2T_{1\nabla}$ with a single free counterterm $c_s^2$, and applying to it the ``running'' (of $c_s^2$) and ``prediction'' tests described above, calibrated in the same way (Section~\ref{sssec:meth.break.calib}). $\kmaxmat$ is the smaller of the two breakdown scales. For the running of $c_s^2$ we use $k_{\rm ref}=0.225\Mpci$, since $c_s^2$ is poorly constrained on larger scales. If the pressure model breaks down at the same scale as this matter control scale, its reach is plausibly limited by the nonlinearity of the matter field; if it breaks down at a different scale, the limit is specific to the additional non-linear effects associated with gas thermal pressure.

  \subsubsection{Calibration of breakdown triggers}\label{sssec:meth.break.calib}
    The approximations used in our analysis (e.g. the use of Gaussian analytical covariances, propagation of parameter uncertainties in the ``prediction'' test, assumption of Gaussian errors for $b_1$ in the ``running'' test) require us to evaluate how often a given test is expected to report a breakdown of the model, in order to calibrate the metrics used to determine the breakdown scale $\kmax$. To do so, we build mock data in which the model is exact by construction. For each model, and at $z=0,\,1,\,2,\,3$, we take the coefficients of the joint fit at $\kmax=0.25\Mpci$ (a wavenumber no larger than any of the breakdown scales we report in Section~\ref{ssec:results.break}), and evaluate Eqs.~\eqref{eq:pmp} and \eqref{eq:ppp} with them in every bin up to $0.55\Mpci$. These smooth spectra are the truth of the mock universe: in it the model, with constant coefficients, holds on all scales. We generate 300 independent realisations of Gaussian noise with the covariance of Eq.~\eqref{eq:cov}, and analyse each mock following the same procedures as the FLAMINGO data. Since in this case the correct answer is that there is no breakdown below $0.55\Mpci$, every breakdown a test reports is a false alarm, and the fraction of mocks that report one is the false-alarm rate. We thus calibrate each of the tests described in the previous section as follows:
  \begin{figure*}
    \centering
    \includegraphics[width=0.95\textwidth]{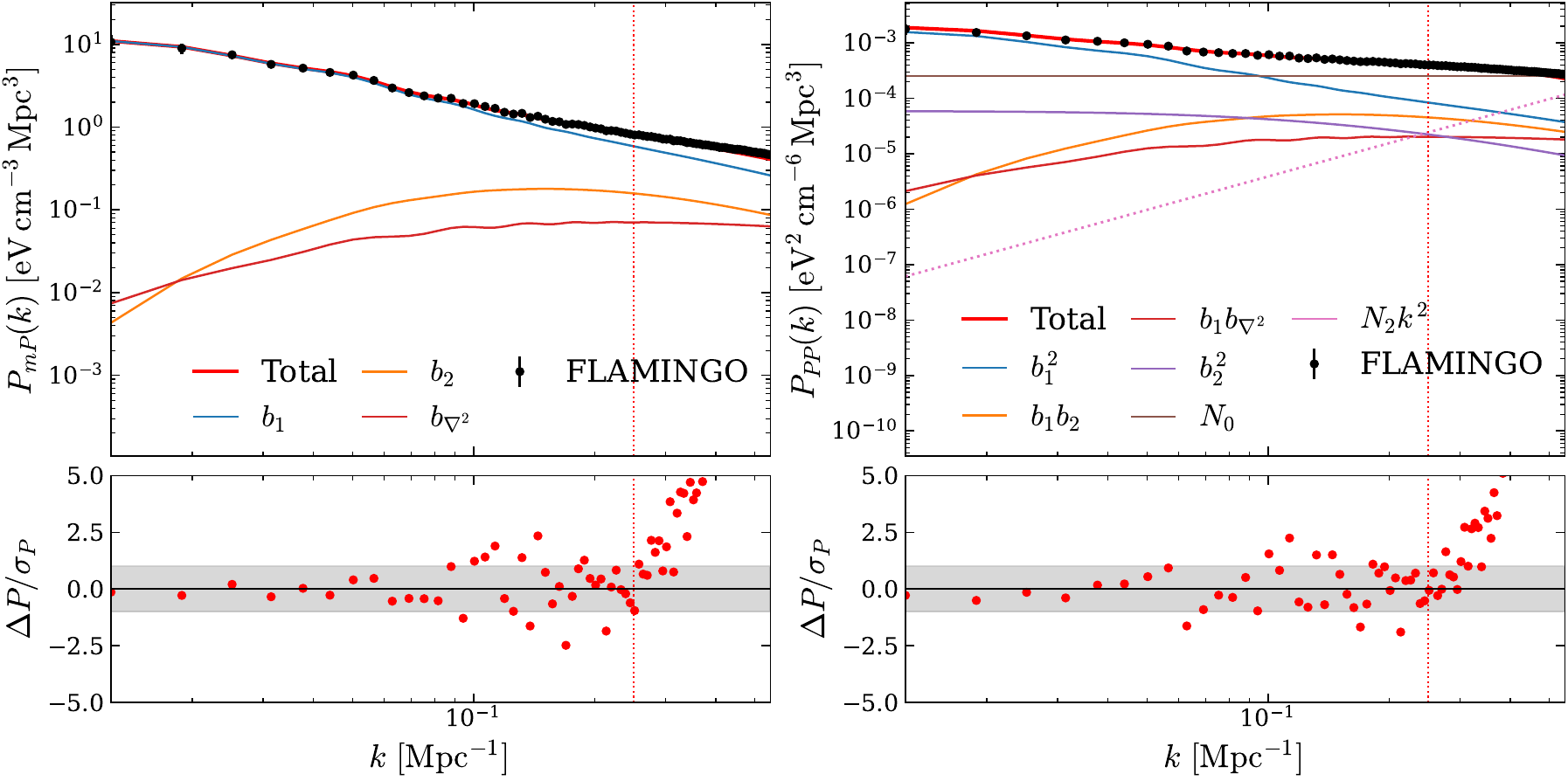}
    \caption{Top: matter--pressure (left) and pressure--pressure (right) spectra of the fiducial FLAMINGO simulation at $z=0$ (points), in physical units, with the joint Model C fit up to $\kmax=0.25\Mpci$ (dotted vertical line), extrapolated beyond it with fixed coefficients (red). Thin lines show the individual EFT terms of each spectrum (absolute values; dotted where negative). Bottom: residuals, data minus model, in units of the data error; the grey band is $\pm1\sigma$.}\label{fig:pk}
  \end{figure*}

    \begin{itemize}
      \item The {\bf consistency} test, with $p$ values derived assuming a $\chi^2$ distribution with 4 degrees of freedom (3 in the case of Model C), with the rule above, reports a false alarm in 2--6 per cent of mocks for every model and redshift, and needs no adjustment.
      \item The {\bf running} test with a threshold $S_{\rm thr}=2$ (which would naively correspond to a probability $p\simeq0.05$) reports failures in 6--10\% of mocks for models A1, A2 and C, and up to 29\% for Model B. The excess arises because the test is applied at many values of $\kmax$. For each model and redshift we therefore raise $S_{\rm thr}$ until the failure rate is 5 per cent, which gives $S_{\rm thr}=2.10$--2.35 for models A1, A2 and C, and $S_{\rm thr}=2.35$--3.40 for Model B, interpolated linearly in redshift.
      \item The {\bf prediction} test, with $p$-values calculated assuming a $\chi^2$ distribution, reports a false alarm in 12--26\% of the mocks. The excess is almost entirely due to the first few bins, with $k_1\lesssim0.25\Mpci$. There, some of the EFT coefficients are poorly constrained, and their uncertainties cannot be propagated reliably. For example a $\chi^2$ $p$-value of $p<0.01$ is reported in 5--27\% of mocks. The failure rate is closer to its $\chi^2$ value for larger $k_1$. We therefore calibrate $p$ in each window on the mocks, replacing the thresholds 0.01 and 0.05 by the 1st and 5th percentiles of the $\chi^2$ $p$-value of that window in the mocks, which brings the false-alarm rate down to 3--6 per cent. We interpolate these thresholds in redshift.
\end{itemize}
For the matter control scale $\kmaxmat$ we follow the same procedure, with the true spectrum taken from the fit of $\Pmm$ up to $0.80 \Mpci$, with 300 mocks at each of the seven redshifts, a running threshold that gives a 5 per cent false-alarm rate, and prediction thresholds set at the 1st and 5th percentiles of the mock $p$-values in each window. For the extended Model C$+N^{(2)}_{mP}$ of Section~\ref{sssec:results.break.modvar}, the mocks and the calibrated thresholds extend to $0.80\Mpci$.

\section{Validity of 1-loop EFT for thermal pressure}\label{sec:results}
  Before quantifying the breakdown scale of the EFT model for thermal pressure, let us examine its ability to reproduce the FLAMINGO pressure power spectra qualitatively. Figure~\ref{fig:pk} shows the matter--pressure and pressure--pressure power spectra in the fiducial FLAMINGO simulation at $z=0$, compared with the EFT prediction within Model C, with the EFT parameters determined from scales $k\leq 0.25\Mpci$. Within the fitted range, the model describes both spectra to the precision of the data ($\chi^2=64.5$ for 71 degrees of freedom). The residuals are a few per cent at $k\lesssim0.1\Mpci$, where cosmic variance dominates, and about 1\% near $\kmax$. Beyond this scale, the extrapolation falls increasingly below the data, by 2 and 1 per cent for $\Pmp$ and $\Ppp$ at $k=0.30\Mpci$, 6 and 4 per cent at 0.40, and 11 and 15 per cent at $0.55\Mpci$. The figure also shows the contributions from the different EFT terms to the total power spectra. Although not exactly degenerate, the terms involving $b_2$ and $b_{\nabla^2}$ have a similar broadband shape, and their amplitude is significantly lower than the linear $b_1$ and stochastic contributions. Together, these two effects lead to the relatively large uncertainties in the recovered values of $b_2$ and $b_{\nabla^2}$ (and $b_{s^2}$ in the case of Model A2) discussed in Section \ref{ssec:meth.break}. 
  
  In the rest of this section, we first establish a hierarchy of the EFT models introduced in Section \ref{ssec:model.var}, based on their ability to improve the fit to the FLAMINGO data, and then quantify the breakdown scale of the EFT parametrisation using the criteria outlined in Section \ref{ssec:meth.break}. 

  \subsection{Model comparison}\label{ssec:results.models}
    \begin{figure*}
      \centering
      \includegraphics[width=0.95\textwidth]{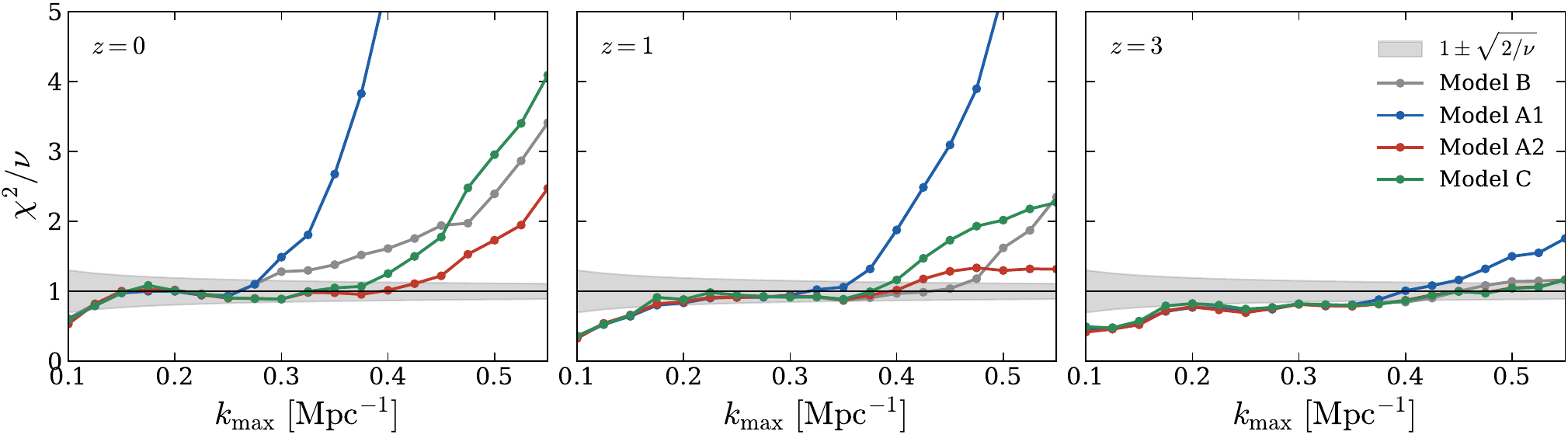}
      \caption{Reduced $\chi^2$ of the joint fit to $\Pmp$ and $\Ppp$ as a function of $\kmax$ for Model B (grey; free constant $N_{mP}$), Model A1 (blue; constant $N_{PP}$), Model A2 (red; $N_{PP}=N_{PP}^{(0)}+N_{PP}^{(2)}(k/k_*)^2$) and Model C (green; Model A2 with $b_{s^2}=0$) at $z=0$, 1 and 3. The grey band is $1\pm\sqrt{2/\nu}$ for Model A2.}
      \label{fig:chi2models}
    \end{figure*}
    \begin{figure*}
      \centering
      \includegraphics[width=0.95\textwidth]{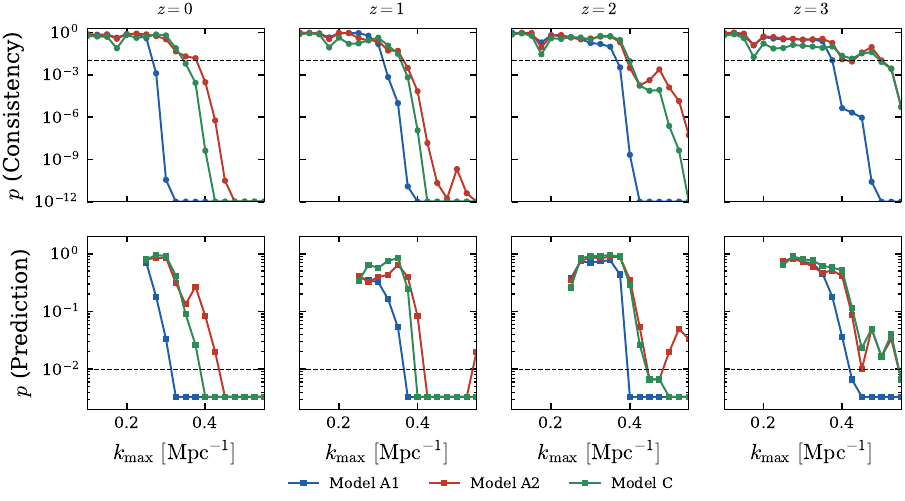}
      \caption{Top: $p$-value of the consistency test (shared versus separate biases) as a function of $\kmax$. Bottom: mock-calibrated $p$-value (Section~\ref{sssec:meth.break.calib}) of predicting the window $(\kmax-0.1,\kmax]$ from a fit up to $\kmax-0.1$; points on the lower edge have $p\le1/301$, the resolution of the 300 mocks. Blue: Model A1 (constant $N_{PP}$); red: Model A2 ($N_{PP}=N_{PP}^{(0)}+N_{PP}^{(2)}(k/k_*)^2$); green: Model C (Model A2 with $b_{s^2}=0$). The dashed line is $p=0.01$.}\label{fig:tests}
    \end{figure*}
    \begin{figure*}
      \centering
      \includegraphics[width=0.95\textwidth]{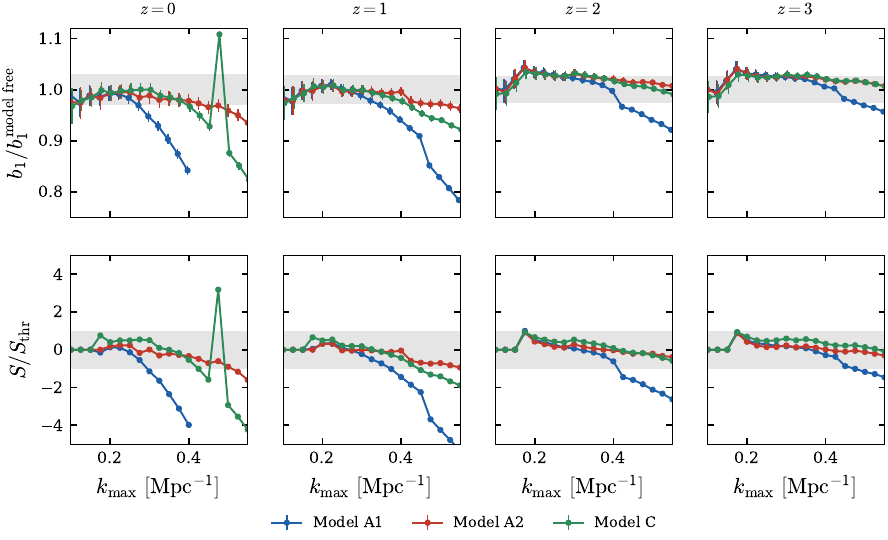}
      \caption{Top: linear bias from the joint fit relative to the model-free value from $\Pmp/\Pmm$ at $k\le0.05\Mpci$ (grey band: its $1\sigma$ error). Bottom: running statistic $S$ of Eq.~\eqref{eq:S} in units of the mock-calibrated threshold; the grey band is $|S|<S_{\rm thr}$. Blue: Model A1; red: Model A2; green: Model C. Model A1 at $z=0$ is shown up to $\kmax=0.4\Mpci$, beyond which its fit is numerically unreliable. The isolated spike of Model C at $z=0$, $\kmax=0.475\Mpci$, beyond its breakdown scale, is due to a jump to a second minimum of $\chi^2$ along the $b_2$--$b_{\nabla^2}$ degeneracy (Section~\ref{ssec:results.break}). }\label{fig:running} 
    \end{figure*}
    Figure~\ref{fig:chi2models} shows the $\chi^2/\nu$ of the joint fit for models A1, A2, B, and C. 
    
    We find that Model A2 generally outperforms A1 at all redshifts, and B at low redshifts. In the case of Model A1, this is not surprising, as A2 has one additional free parameter, the scale-dependent stochastic bias term $N_{PP}^{(2)}$ for the pressure auto-correlation. We see that Model A1 becomes increasingly worse beyond $\kmax\simeq0.3\Mpci$, where $\Delta\chi^2=53$ at $z=0$ with respect to Model A2. In terms of overall goodness of fit, Model A1 first fails a basic $\chi^2$ test (i.e. first exceeding the expected mean plus one standard deviation) at $\kmax\in[0.3\Mpci,0.45\Mpci]$ in the redshift range $z\in[0,3]$, while Model A2 first fails at $\kmax=0.425$--$0.45\Mpci$ for $z\leq1$, and only at the end of our range, $0.55\Mpci$, at $z\geq2.5$. Examining the values of the EFT parameters, we find that Model A1 fails the consistency test (Section~\ref{ssec:results.break}) precisely on the scales where the scale-dependent stochastic amplitude $N_{PP}^{(2)}$ of Model A2 is first detected at the $2\sigma$ level ($\kmax=0.275$ and $0.325\Mpci$ at $z=0$ and 1, respectively). The data therefore show a clear preference for a model with a scale-dependent stochastic component in $\Ppp$.

    The figure also shows that Model B, containing a constant stochastic parameter for $\Pmp$ is disfavoured at $z=0$ with respect to Model A2, even though both models have the same number of parameters. At higher redshifts this evidence is less clear. However, the study presented in Section \ref{sssec:results.break.modvar}, where we explore the inclusion of higher-derivative stochastic terms in $\Pmp$, suggests that an equivalent improvement in the goodness of fit may be gained by adding such a term, which is better theoretically motivated than a constant $N_{mP}$.

    Fig. \ref{fig:chi2models} also shows that Model C, with one parameter less than Model A2 (having fixed $b_{s^2}=0$), achieves an equivalent best-fit $\chi^2$ up to $\kmax=0.325\Mpci$ at $z=0$, $0.35\Mpci$ at $z=1$, and over the full range explored at $z=3$. Thus, assuming a similar breakdown scale for both models (which is the case, as we will see in the next section), Model C is favoured from a Bayesian/Occam's razor perspective.

    In summary, we find no strong evidence that a (theoretically forbidden) constant stochastic component is needed in $\Pmp$, and we find no evidence that pressure statistics depend on the tidal field at one-loop order within the range of validity of Model C (although the breakdown scales of models A2 and C still need to be established).  For this reason, we will, in what follows, discard model B and focus on models A1, A2, and C.

  \subsection{Determining the breakdown scale}\label{ssec:results.break}
    We now use the three tests described in Section \ref{ssec:meth.break} to estimate the breakdown scale of the 1-loop EFT predictions for thermal pressure. Fig. \ref{fig:tests} shows the $p$-values associated with the ``consistency'' and ``prediction'' tests. As a reminder, the ``consistency'' test verifies that the same biases describe both $\Ppp$ and $\Pmp$, while the ``prediction'' test verifies that the EFT parametrisation calibrated over a given range of scales can predict the power spectra on smaller scales. The $p$ values were recalibrated in the ``prediction'' test using Gaussian mock realisations, as described in Section \ref{sssec:meth.break.calib}.
    
    The ``consistency'' test displays a sharp failure for all three models at different scales. At $z=0$ the $p$-value drops from 0.4 at $\kmax=0.25\Mpci$ to $10^{-3}$ at 0.275 for Model A1, whereas the breakdown scale is $0.375\Mpci$ for A2 and $0.325\Mpci$ for Model C. At higher redshift A2 and C have similar breakdown scales, reaching $\kmax=0.40$ and $0.475\Mpci$, respectively, at $z=3$. Model A1 trails behind both A2 and C, approaching them at high redshifts.

    Interestingly, the ``prediction'' test shows a similar behaviour. The predictive power of Model A1 drops quickly after $\kmax\simeq0.30\Mpci$ at $z=0$, growing to $\kmax\simeq0.4\Mpci$ at $z=3$. Model A2 does better, with a breakdown scale that remains above $\kmax\gtrsim0.4\Mpci$ at all redshifts. Model C starts off at $\kmax=0.375\Mpci$ at $z=0$, quickly matching Model A2 at higher redshifts. In general, the breakdown scale estimated through the ``prediction'' test is consistently higher (by $\Delta k\simeq0.025$--$0.05\Mpci$) than that associated with the ``consistency'' test.

    The results of the ``running'' test are shown in Figure~\ref{fig:running}. The figure shows the value of $b_1$ relative to the ``model-free'' value found from the ratio $\Pmp/\Pmm$ on large scales, as a function of the $\kmax$ used in the fit. The bottom panels of the figure show the value of the $S$ statistic from Eq. \ref{eq:S} as a fraction of the threshold, calibrated as described in Section \ref{sssec:meth.break.calib}. The value of $b_1$ from Model A1 follows the model-free value and drifts away from it, with a formal breakdown at $\kmax=0.275\Mpci$ at $z=0$, rising to $\kmax=0.45\Mpci$ at $z=3$. In turn, Model A2 follows the model-free value up to larger $\kmax$, deviating significantly only at $z\leq0.5$ within the range of scales considered here. Model C performs similarly, with breakdown scales of 0.40--$0.425\Mpci$ at $z\leq1$, and no significant running below $0.55\Mpci$ at higher redshifts. The isolated excursion of Model C at $z=0$ and $\kmax=0.475\Mpci$, well beyond its breakdown scale, is caused by the fit jumping to a second minimum of $\chi^2$ along the $b_2$--$b_{\nabla^2}$ degeneracy. The changes in $b_2$ and $b_{\nabla^2}$ between the two minima do not cancel exactly, and $b_1$ absorbs the remainder.

    \begin{table*}
      \renewcommand{\arraystretch}{1.2} 
      \setlength\extrarowheight{1pt}
      \centering
      \begin{tabular}{|l | lll | lll | lll | ll|}
      \hline
      \multicolumn{1}{|c}{} & \multicolumn{3}{c|}{Model A1} & \multicolumn{3}{c|}{Model A2} & \multicolumn{3}{c|}{Model C} & \multicolumn{2}{c|}{Reference} \\
      \hline
      $z$ & $\kmax^{\rm C}$ & $\kmax^{\rm R}$ & $\kmax^{\rm P}$ & $\kmax^{\rm C}$ & $\kmax^{\rm R}$ & $\kmax^{\rm P}$ & $\kmax^{\rm C}$ & $\kmax^{\rm R}$ & $\kmax^{\rm P}$ & $\kmaxmat$ & $k_{\rm NL}$ \\
      \hline
      0.0 & 0.25 & 0.275 & 0.30 & 0.375 & 0.50 & 0.425 & 0.325 & 0.40 & 0.375 & 0.275 & 0.17 \\
      0.5 & 0.275 & 0.325 & 0.325 & 0.375 & 0.50 & 0.40 & 0.325 & 0.425 & 0.375 & 0.25 & 0.29 \\
      1.0 & 0.30 & 0.35 & 0.35 & 0.35 & $\geq$0.55 & 0.40 & 0.35 & 0.425 & 0.375 & 0.275 & 0.50 \\
      1.5 & 0.325 & 0.40 & 0.375 & 0.375 & $\geq$0.55 & 0.40 & 0.375 & $\geq$0.55 & 0.40 & 0.35 & 0.89 \\
      2.0 & 0.35 & 0.40 & 0.375 & 0.375 & $\geq$0.55 & 0.425 & 0.375 & $\geq$0.55 & 0.425 & 0.40 & 1.6 \\
      2.5 & 0.35 & 0.425 & 0.40 & 0.375 & $\geq$0.55 & 0.425 & 0.40 & $\geq$0.55 & 0.425 & 0.40 & 2.8 \\
      3.0 & 0.375 & 0.45 & 0.40 & 0.40 & $\geq$0.55 & 0.425 & 0.475 & $\geq$0.55 & $\geq$0.55 & 0.475 & 5.1 \\
      \hline
      \end{tabular}
      \caption{Breakdown wavenumbers in $\mathrm{Mpc}^{-1}$ for the fiducial FLAMINGO simulation from the ``consistency'' (C), ``running'' (R), and ``prediction'' (P) tests described in Section \ref{ssec:meth.break}, for Models A1, A2 and C.  Each test is calibrated on mocks of its own model. Entries with $\geq$ mean that the test does not fail up to the highest wavenumber tested here. The final breakdown scale of each model is the smallest of its three entries. The last two columns show the EFT breakdown scale for the matter power spectrum, from the same ``running'' (of $c_s^2$) and ``prediction'' tests, and the non-linear scale (defined in Section \ref{ssec:meth.break}).}\label{tab:kbreak}
    \end{table*}
    Table~\ref{tab:kbreak} lists the breakdown scales of each model from the three tests as a function of redshift. Since a valid model must pass all three tests, its final breakdown scale is the smallest of the three, shown in Fig.~\ref{fig:kbreak}. In practice this is always set by the ``consistency'' test, with the ``prediction'' test lying $\Delta\kmax=0.025$--$0.05\Mpci$ above it (more for Model C at $z=3$). For Model A1, $\kmax$ rises from $0.25\Mpci$ at $z=0$ to $0.375\Mpci$ at $z=3$. In turn, Model A2 recovers a relatively constant value of $\kmax\in[0.35,0.40]\Mpci$ over the same redshift range, while $\kmax$ grows steadily from $0.325\Mpci$ to $0.475\Mpci$ for Model C. The table and figure also show the two reference scales, $k_{\rm NL}$ and the EFT breakdown scale for the matter power spectrum $\kmaxmat$. We find that, at $z\leq1.5$, the breakdown scales of Models A2 and C are larger than $\kmaxmat$, while at $z\geq2$ they are equal to it or smaller. This may be understood as follows: at late times gas pressure is dominated by the most massive haloes \citep[$M\gtrsim10^{14}\,M_\odot$;][]{2005.00009,LaPosta2024}, which are relatively scarce. The associated halo shot noise (leading to the large 1-halo term in the halo model description of pressure statistics) is thus a large contribution to the pressure auto-correlation, extending the range of scales over which the stochastic component of the EFT model can describe the data with a small number of parameters \citep{2005.00009}. This large stochastic component also contributes to the uncertainties of $\Pmp$, making it easier to fit the cross-correlation. At higher redshifts, a wider range of halo masses contribute effectively to the total pressure, and baryonic feedback processes play a larger role in shaping the spatial distribution and thermodynamics of gas. These non-gravitational processes likely enhance the impact of higher-order and non-local operators in the EFT expansion, making it harder to describe pressure statistics with a simple 1-loop model. 

    \subsubsection{Impact of feedback on the breakdown scale}\label{sssec:results.break.feedback}
      To test the impact of feedback on the breakdown scale of the 1-loop EFT model, we repeated our analysis for the fgas$+2\sigma$ and fgas$-8\sigma$ FLAMINGO simulations, with weaker and stronger AGN feedback than the fiducial simulation. Since the ``consistency'' test sets the final breakdown scale of every model, we focus on it. For Model A1 its breakdown scale changes by at most $0.025\Mpci$ at all redshifts. The same is true for Models A2 and C at $z\leq1.5$, while at higher redshift stronger feedback extends their range of validity: in fgas$-8\sigma$ the breakdown scale of Model A2 moves to $\geq0.55\Mpci$ at $z\geq2.5$ (from 0.375--$0.40\Mpci$), and that of Model C to $0.50\Mpci$ at $z=2$ and 2.5 (from 0.375--$0.40\Mpci$). The breakdown scales at $z\leq1.5$ are therefore robust to the strength of AGN feedback. Model C is still able to outperform Models A1 and A2 in terms of simplicity and numerical stability. The actual values of the fitted parameters, particularly $b_1$, are more sensitive to feedback and cosmology than the breakdown scales themselves, as we discuss in Section \ref{ssec:results.univ}.

    \subsubsection{Additional model choices}\label{sssec:results.break.modvar}

    \begin{figure}
      \centering
      \includegraphics[width=\columnwidth]{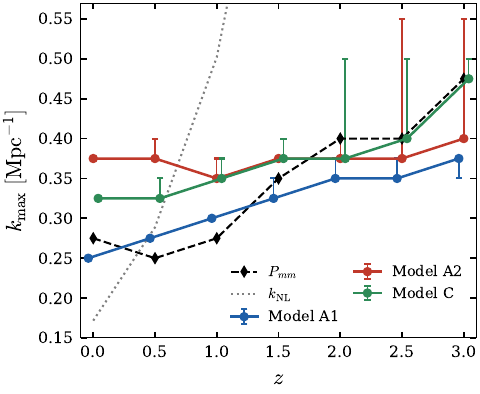}
      \caption{Final breakdown wavenumber (the smallest of the three entries of Table~\ref{tab:kbreak}, always set by the consistency test) versus redshift for Model A1 (blue), Model A2 (red) and Model C (green). Error bars span the consistency breakdown scales of the fgas$+2\sigma$ and fgas$-8\sigma$ runs; upper ends at $0.55\Mpci$ are lower limits (the end of our $\kmax$ range). Black dashed: breakdown scale of the one-loop matter power spectrum, $\kmaxmat$; grey dotted: non-linear scale $k_{\rm NL}$.}\label{fig:kbreak}
    \end{figure}
      \begin{figure}
        \centering
        \includegraphics[width=\columnwidth]{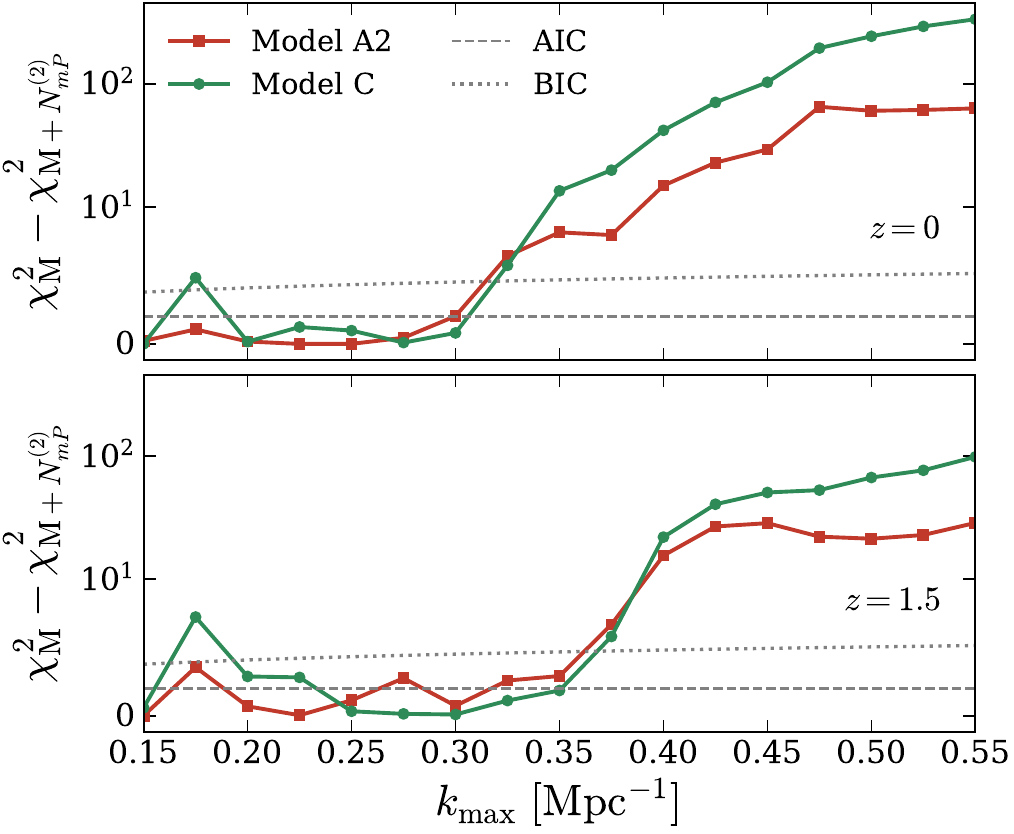}
        \caption{Improvement in the best-fit $\chi^2$ from adding the cross stochastic term $N^{(2)}_{mP}(k/k_*)^2$ to $\Pmp$, for Model A2 (red) and Model C (green), as a function of $\kmax$ at $z=0$ (top) and $z=1.5$ (bottom). Grey lines: the break-even values of the Akaike ($\Delta\chi^2=2$, dashed) and Bayesian ($\Delta\chi^2=\ln n$, dotted) information criteria for one additional parameter, with $n$ the number of data points. The vertical axis is logarithmic above 10.}\label{fig:cross}
      \end{figure}
      We test the impact of three more variations in the EFT model on its performance. First, using $(k/k_*)^2P_{\rm 1\text{-}loop}$ instead of $(k/k_*)^2P_{\rm lin}$ for the higher-derivative template, which differ at two-loop order, extends the ``consistency'' breakdown scale of Model A2 to 0.40--$0.425\Mpci$ at $z\le1$ and to $\ge0.55\Mpci$ at $z\ge1.5$. The impact on Model A1 is minimal, however, highlighting the importance of the scale-dependent stochastic component of $\Ppp$. Secondly, propagating the matter counterterm, with $c_s^2$ fitted to $\Pmm$ from the simulation (e.g. $c_s^2=3.7$ at $z=0$, fitted up to $\kmaxmat$), leaves the ``consistency'' breakdown scale of every model unchanged at every redshift, and hence also the final breakdown scales. The ``running'' and ``prediction'' breakdown scales of Model C move inwards by at most $0.025\Mpci$. 
      
      Finally, we explore the impact of including a higher-derivative stochastic component in the matter--pressure cross-spectrum of the form $N_{mP}=N_{mP}^{(2)}(k/k_*)^2$. Figure \ref{fig:cross} shows the improvement in the best-fit $\chi^2$ obtained by adding an $N^{(2)}_{mP}$ contribution to our two most successful models, Model A2 and Model C. The inclusion of such a term leads to a significant improvement in the $\chi^2$ on scales $\kmax\gtrsim0.35\Mpci$, more so in the case of Model C, which has fewer free parameters, than Model A2. Repeating the ``consistency'', ``prediction'', and ``running'' tests for Model C$+N^{(2)}_{mP}$, extending the $\kmax$ range into the folded bins, we find that this additional term extends the breakdown scale significantly, to $0.425\Mpci$ at $z=0$ and 0.475--$0.675\Mpci$ at $z\geq0.5$. However, $N^{(2)}_{mP}$ is degenerate with the bias coefficients: at fixed $\kmax$, the uncertainty on $b_1$ is $\sim25$ per cent larger than in Model C, so that, even at the extended breakdown scales, $b_1$ is only 5--12 per cent more precise than in Model C at its own breakdown scale. Furthermore, adding the theoretically forbidden constant stochastic term $N^{(0)}_{mP}$ to Model A2 leads to a comparable $\chi^2$ improvement. Thus, these extensions likely reflect the absorption of missing terms in the bias expansion, rather than a genuine cross-correlation stochastic contribution. We note, however, that the significant improvement in the breakdown scale achieved by this additional term may be used in the interpretation of measurements of gas pressure statistics within EFT to increase the fitting range when necessary (e.g. when smaller scales than intended are included in the data in SZ-shear correlations due to the contribution from low-redshift structures allowed by the lensing kernel \citep{Troster2022,2609.31774}).

  \subsection{The impact of cosmology and feedback on the EFT parameters}\label{ssec:results.univ}
    Having established the validity of the EFT parametrisation to describe thermal pressure statistics at one-loop order, as well as its range of validity, we fit the EFT parameters of Model C to the measurements of $\Ppp(k,z)$ and $\Pmp(k,z)$ in the FLAMINGO simulations. Specifically, we focus on the fiducial simulation (L1\_m9), its variations with different AGN feedback strengths, within the FLAMINGO thermal feedback model, (fgas$\pm N\sigma$), and the simulations run with a different cosmological model, favoured by weak lensing surveys \citep{2202.07440}, and characterised  by a lower value of the $S_8\equiv\sigma_8\sqrt{\Omega_m/0.3}$ parameter (LS8, and its feedback variation LS8\_fgas$-8\sigma$). We fit each run up to the final breakdown scale of Model C in the fiducial simulation at each redshift (Table~\ref{tab:kbreak}; $\kmax=0.325$--$0.475\Mpci$), using the same scale cut for all runs so that their differences reflect only their different physics. We sample the posterior distribution of the EFT parameters with \texttt{emcee} \citep{ForemanMackey2013}. For Model C at these scale cuts the posterior is unimodal, and its 68 per cent half-widths agree with the linearised errors of the best fit to within 13 per cent.
    \begin{figure}
      \centering
      \includegraphics[width=\columnwidth]{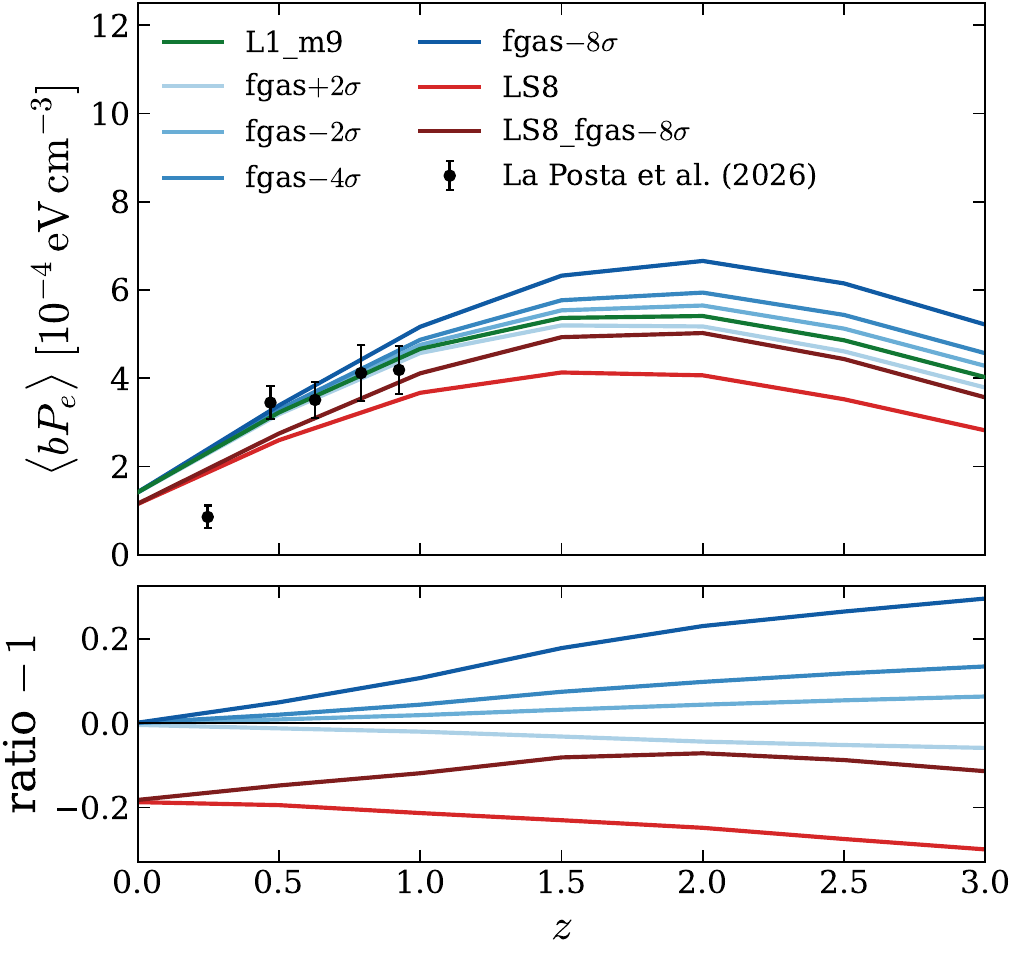}
      \caption{Bias-weighted mean electron pressure $\langle bP_e\rangle\equiv b_1$, in physical units, as a function of redshift for the fiducial FLAMINGO simulation, its fgas$\pm N\sigma$ variations, and the low-$S_8$ simulations, from the joint Model C fit at the scale cuts of Section~\ref{ssec:results.univ} (lines: MCMC posterior median; the 16--84 per cent ranges, 0.5--1.3 per cent for the fiducial run, are narrower than the lines). Black points: tomographic tSZ$\times$galaxy measurement of \citet{2603.04269}. Bottom: relative deviation with respect to the fiducial FLAMINGO prediction.}\label{fig:b1z}
    \end{figure}

    The resulting measurements of $b_1$ are shown in Fig. \ref{fig:b1z}, reported in terms of the so-called ``bias-weighted mean electron pressure'' $b_1\equiv\langle bP_e\rangle$. The bottom panel of the figure shows the relative difference of each simulation with respect to L1\_m9. We find that, for a fixed cosmology, the simulations with different feedback strengths recover the same value of $\langle bP_e\rangle$ within $0.5\%$ at $z=0$, and the differences between them remain below $5\%$ at $z=0.5$. At higher redshifts, the impact of AGN feedback becomes more important, with differences of up to $11\%$ at $z=1$, and up to $30\%$ by $z=3$. Stronger AGN feedback, as implemented in FLAMINGO, leads to consistently higher values of $\langle bP_e\rangle$ at these redshifts, showing that feedback leads to an overall increase in the effective mass-weighted temperature of gas in the haloes that dominate the total pressure budget at high redshifts. A $6\%$ lower value of $S_8$ leads to a $19\%$ lower value of $\langle bP_e\rangle$ at $z=0$, showing the strong dependence of this quantity on cosmology at low redshifts, with an approximate scaling of $\langle bP_e\rangle\propto S_8^{3.4}$. These results are in agreement with those of \citet{2605.11083}, who studied $\langle bP_e\rangle$ across all the FLAMINGO simulations, and highlighted the distinct dependence on cosmology and feedback on different redshift ranges. The Figure also shows the measurements of $\langle bP_e\rangle$ from \citet{2603.04269}, extracted from the cross-correlations of multi-frequency {\sl Planck} data and a suite of galaxy samples, marginalising over contamination from the Cosmic Infrared Background. At redshifts $z\gtrsim0.5$, the measurements are in good qualitative agreement with the value of $\langle bP_e\rangle$ from the fiducial FLAMINGO cosmology, with the measurement errors too large to distinguish between the different feedback strengths. The low-redshift measurement, at $z\simeq0.25$, is significantly lower than both the fiducial and low-$S_8$ FLAMINGO predictions. While this is in qualitative agreement with the preference for a low $S_8$ in current $\langle bP_e\rangle$ measurements discussed in \citet{2605.11083}, this measurement should be treated with care, as it may be more strongly affected by non-linear galaxy biasing than the higher-redshift measurements due to sky projection effects.

\begin{figure}
      \centering
      \includegraphics[width=\columnwidth]{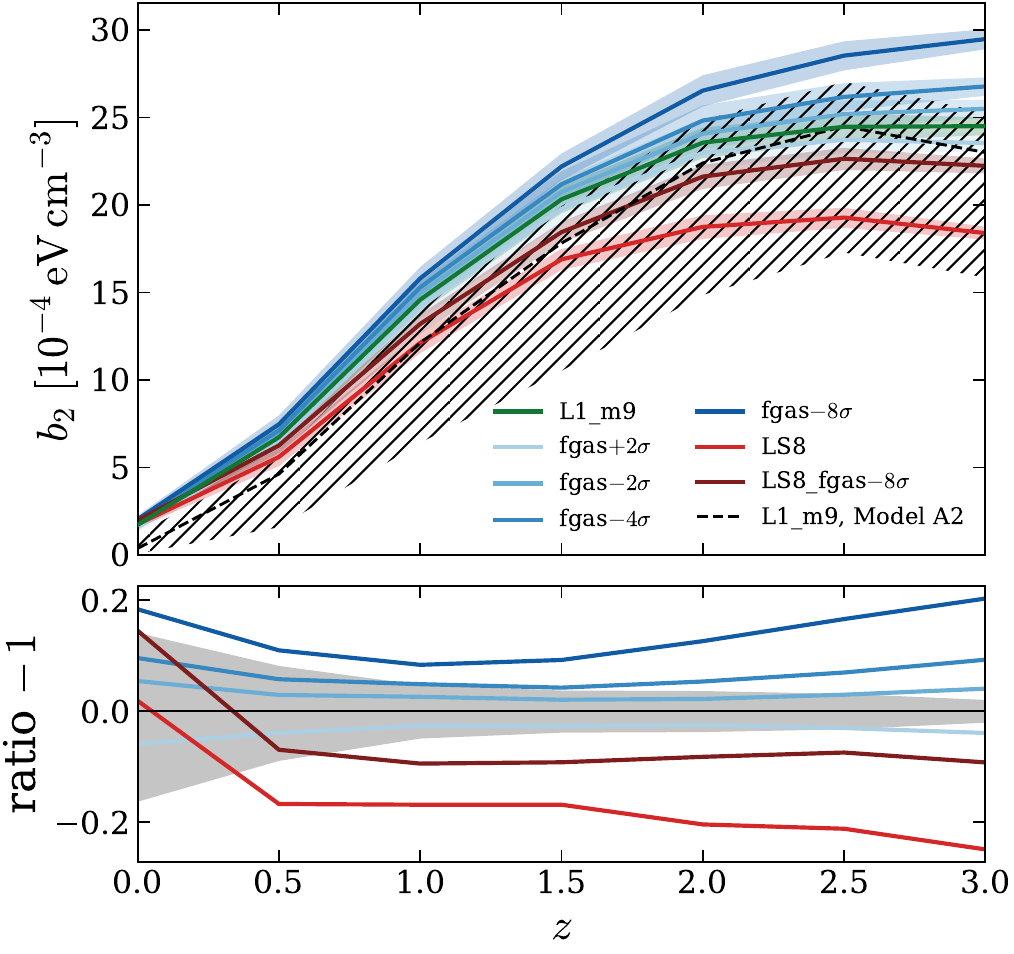}
      \caption{Quadratic bias $b_2$, in physical units, as a function of redshift for the runs of Fig.~\ref{fig:b1z}, from the joint Model C fit at the scale cuts of Section~\ref{ssec:results.univ} (lines: MCMC posterior median; bands: 16--84 per cent range). Dashed black line and hatched band: the fiducial run with Model A2 (at the Model A2 scale cuts of Table~\ref{tab:kbreak}), for comparison. Bottom: relative deviation from the fiducial FLAMINGO simulation; the grey band is the 68 per cent uncertainty of the fiducial run.}\label{fig:b2z}
    \end{figure}

\begin{figure}
      \centering
      \includegraphics[width=\columnwidth]{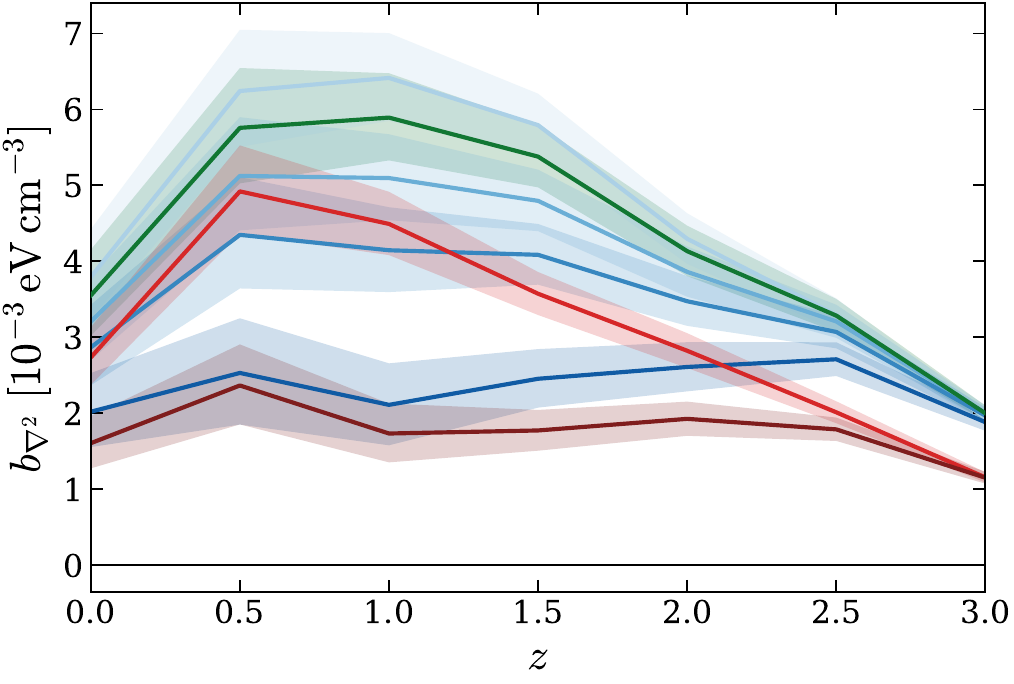}
      \caption{Higher-derivative bias $b_{\nabla^2}$, in physical units, as a function of redshift for the runs of Fig.~\ref{fig:b1z} (colours as in Fig.~\ref{fig:b2z}), from the joint Model C fit at the scale cuts of Section~\ref{ssec:results.univ} (lines: MCMC posterior median; bands: 16--84 per cent range). The fitted $b_{\nabla^2}$ also absorbs the matter counterterm (Section~\ref{ssec:model.eft}), which lowers it by between $4c_s^2b_1$ (in $\Ppp$) and $8c_s^2b_1$ (in $\Pmp$). For the fiducial cosmology this shift is comparable to $b_{\nabla^2}$ itself at $z\lesssim0.5$, where $c_s^2$ is largest, and falls below 25 per cent of it at $z\geq1.5$.}\label{fig:bnabla2z}
    \end{figure}

    Figures \ref{fig:b2z} and \ref{fig:bnabla2z} show analogous measurements of $b_2$ and $b_{\nabla^2}$ as a function of redshift for the different FLAMINGO simulations. As we discussed in Section \ref{ssec:meth.break}, these parameters are measured with much poorer precision than $b_1$, and hence we also display their 1$\sigma$ uncertainties. In the case of $b_2$, the behaviour is similar to that of $b_1$: stronger feedback leads to larger values of $b_2$, and lowering $S_8$ leads to a lower $b_2$ (except at $z=0$, where the low-$S_8$ runs agree with the fiducial one within the uncertainties). However, in this case the segregation between the cosmology and feedback dependence is less clear than in the case of $b_1$. To further highlight the enhanced degeneracy between the second-order bias parameters $b_2/b_{s^2}/b_{\nabla^2}$ in the case of Model A2, the figure also shows the value of $b_2$ measured in the fiducial FLAMINGO simulation for this model. The measurement errors are significantly larger than in the case of Model C, and the results are more numerically unstable.
    
    Turning to $b_{\nabla^2}$, its relative uncertainty is larger (16 per cent at $z=0$, decreasing to 5 per cent at $z=3$ for the fiducial run), but some clear trends emerge. Unlike $b_1$ and $b_2$, $b_{\nabla^2}$ decreases for stronger feedback, by up to 64 per cent for fgas$-8\sigma$ at $z=1$, with the effect becoming smaller at $z\gtrsim2$. A lower $S_8$ also reduces $b_{\nabla^2}$, by 15--40 per cent. Since stronger feedback raises $b_1$ and $b_2$ but lowers $b_{\nabla^2}$, while a lower $S_8$ lowers all three, combining measurements of $b_2$ and $b_{\nabla^2}$ with $b_1$ may help break degeneracies between feedback and cosmology at intermediate and high redshifts, improving constraints on both. Furthermore, at high redshifts, simulations seem to converge to the a cosmology-dependent value (lower for the low-$S_8$ cosmology), regardless of feedback strength. At $z\lesssim0.5$, however, the interpretation of $b_{\nabla^2}$ is complicated by the matter counterterm that it absorbs (Section~\ref{ssec:model.eft} and Fig.~\ref{fig:bnabla2z}).

\section{Conclusions}\label{sec:concl}
  The statistics of cosmic fluctuations in the thermal pressure of ionised gas is an interesting observational probe of cosmology and astrophysics through the thermal Sunyaev-Zel'dovich effect. Attempts at modelling these signals have typically relied on phenomenological halo-model-like approaches, or on expensive hydrodynamical simulations, dependent on specific sub-grid parametrisations. In this paper we have explored the ability of effective field theory to describe thermal pressure, as a potential avenue to model them from first principles. Doing so could allow us to make robust predictions for a wide range of tSZ cross-correlations, unlocking new powerful probes for cosmology and galaxy evolution.

  We have compared 1-loop EFT predictions for the thermal pressure power spectrum and the matter--pressure cross-spectrum against measurements from the FLAMINGO simulations. To determine the validity of the 1-loop EFT expansion, rather than relying solely on goodness-of-fit statistics, we have carried out three tests: quantifying the self-consistency of the EFT parametrisation to describe both power spectra with the same set of parameters, quantifying the scale-independence of the EFT parameters, and their ability to predict the spectra beyond the fitted range of scales. The ``consistency'' test turns out to be the most stringent of all three, determining the final breakdown scale $\kmax$. It is also relatively robust, allowing us to determine a quantitative breakdown threshold without further calibration. While useful, the ``running'' and ``prediction'' tests, do require recalibration against Gaussian simulations, and generally lead to less conservative estimates of the breakdown scale. Our results, summarised in Figure \ref{fig:kbreak}, show that the EFT expansion can predict pressure statistics up to $\kmax\simeq0.325$--$0.475\Mpci$, depending on redshift, accurately and self-consistently.

  We have repeated this analysis for a number of EFT model variations, exploring the need to include different stochastic, higher-derivative, and tidal field operators. We find no evidence of a constant stochastic term in the matter--pressure cross-correlation within the range of scales where the 1-loop EFT prediction remains valid. In addition to being forbidden on theoretical grounds, this term leads to the same level of improvement as a better motivated higher-derivative stochastic component beyond $k\simeq0.35\Mpci$. In turn, the pressure auto-correlation receives a large stochastic contribution, and we find that both a constant and a higher-derivative component ($N_{PP}=N_{PP}^{(0)}+N_{PP}^{(2)}(k/k_*)^2$) are favoured by the FLAMINGO data. This is as expected, given the sensitivity of gas pressure to contributions from sparse high-mass haloes. Interestingly, we also find no evidence that the EFT model requires a contribution from the second-order tidal operator, and a model without it exhibits a better numerical performance (Sections~\ref{sssec:meth.break.tests} and \ref{ssec:results.univ}). This can be explained on physical grounds, as outlined in Section \ref{ssec:model.pressure}: in the absence of radiative heating and cooling, pressure tracks density along fluid trajectories through a polytropic equation of state. Hence, we can expect the bare pressure field to be largely a function of the diffuse gas density alone. Recent work \citep{2611.31069} has shown, both theoretically and empirically, that diffuse gas in hydrodynamical simulations displays no direct dependence on the tidal field, which then suppresses any such dependence for thermal pressure. The dependence on fluid trajectories, and the impact of non-thermal pressure, may induce a dependence on the tidal field, which could become relevant at higher-loop orders. If however the model remains independent of $s_{ij}$ at all orders, it would significantly reduce the number of operators to be included at any given order. In summary, our results favour Model C, described in Section \ref{ssec:model.var}, and dependent on 5 parameters at 1-loop order: $b_1$, $b_2$, $b_{\nabla^2}$, $N_{PP}^{(0)}$, and $N^{(2)}_{PP}$. 

  While these results are encouraging, further work is needed in order to fully achieve a first-principle, EFT-based description of thermal gas pressure. Such a model should ideally be constructed from the field equations of a two-component fluid, including dark matter and baryons, incorporating the second-order moment of the Boltzmann equation when describing the latter. This would extend previous work by \citet{Lewandowski2015,Braganca2021} to describe the impact of baryons on the matter power spectrum, which would be improved by relating pressure and density within the same formalism, rather than simply assuming an unknown sound speed for the baryon fluid. A potential complication is the treatment of cold gas and stars, which have a direct impact on the properties of the diffuse gas density and pressure, by accounting for a small but not negligible fraction of the total baryon budget. 
  
  Another obvious extension of the present work would be to study the reach of higher-loop order EFT predictions for pressure statistics. Some of the most interesting tSZ observables \citep[e.g. the $y$--shear power spectrum;][]{Troster2022,2609.31774} inevitably receive significant contributions from small physical scales, even on relatively large angular scales, and a higher-order treatment may be required to interpret them within EFT. Further progress may be made by exploring an EFT treatment of baryons, including their pressure, in Lagrangian space, as well as exploiting so-called ``Hybrid EFT'' methods \citep{1910.07097,2101.12187,2103.09820}, which could extend the range of scales over which pressure statistics can be reliably described.

  Finally, the robustness of the linear pressure bias $\langle bP_e\rangle$ at low redshifts to astrophysical feedback processes makes it a potentially powerful cosmological observable, particularly given its steep dependence on $\sigma_8$. Developing methods to predict its cosmology-dependent value precisely and from first principles, would unlock its exploitation together with other cosmological probes of structure.

\section*{Acknowledgments}
  We thank Pedro Ferreira and Adrien La Posta for useful discussions. DA is supported by the Science and Technology Facilities Council (STFC) under grants with reference UKRI1164 and ST/W000903/1, and acknowledges support from the Beecroft Trust.

\bibliographystyle{apsrev4-1}
\bibliography{main}

@article{1909.09102,
 adsurl = {https://scixplorer.org/abs/2020MNRAS.491.5464K},
 archiveprefix = {arXiv},
 author = {{Koukoufilippas}, Nick and {Alonso}, David and {Bilicki}, Maciej and {Peacock}, John A.},
 doi = {10.1093/mnras/stz3351},
 eprint = {1909.09102},
 journal = {\mnras},
 month = {February},
 number = {4},
 pages = {5464-5480},
 primaryclass = {astro-ph.CO},
 title = {{Tomographic measurement of the intergalactic gas pressure through galaxy-tSZ cross-correlations}},
 volume = {491},
 year = {2020}
}

@article{1910.07097,
 adsurl = {https://scixplorer.org/abs/2020MNRAS.492.5754M},
 archiveprefix = {arXiv},
 author = {{Modi}, Chirag and {Chen}, Shi-Fan and {White}, Martin},
 doi = {10.1093/mnras/staa251},
 eprint = {1910.07097},
 journal = {\mnras},
 month = {March},
 number = {4},
 pages = {5754-5763},
 primaryclass = {astro-ph.CO},
 title = {{Simulations and symmetries}},
 volume = {492},
 year = {2020}
}

@article{2005.00009,
 adsurl = {https://scixplorer.org/abs/2020A&A...641A.130M},
 archiveprefix = {arXiv},
 author = {{Mead}, A.~J. and {Tr{\"o}ster}, T. and {Heymans}, C. and {Van Waerbeke}, L. and {McCarthy}, I.~G.},
 doi = {10.1051/0004-6361/202038308},
 eid = {A130},
 eprint = {2005.00009},
 journal = {\aap},
 month = {September},
 pages = {A130},
 primaryclass = {astro-ph.CO},
 title = {{A hydrodynamical halo model for weak-lensing cross correlations}},
 volume = {641},
 year = {2020}
}

@article{2006.14650,
 adsurl = {https://scixplorer.org/abs/2020ApJ...902...56C},
 archiveprefix = {arXiv},
 author = {{Chiang}, Yi-Kuan and {Makiya}, Ryu and {M{\'e}nard}, Brice and {Komatsu}, Eiichiro},
 doi = {10.3847/1538-4357/abb403},
 eid = {56},
 eprint = {2006.14650},
 journal = {\apj},
 month = {October},
 number = {1},
 pages = {56},
 primaryclass = {astro-ph.CO},
 title = {{The Cosmic Thermal History Probed by Sunyaev-Zeldovich Effect Tomography}},
 volume = {902},
 year = {2020}
}

@article{2101.12187,
 adsurl = {https://scixplorer.org/abs/2023MNRAS.524.2407Z},
 archiveprefix = {arXiv},
 author = {{Zennaro}, Matteo and {Angulo}, Raul E. and {Pellejero-Ib{\'a}{\~n}ez}, Marcos and {St{\"u}cker}, Jens and {Contreras}, Sergio and {Aric{\`o}}, Giovanni},
 doi = {10.1093/mnras/stad2008},
 eprint = {2101.12187},
 journal = {\mnras},
 month = {September},
 number = {2},
 pages = {2407-2419},
 primaryclass = {astro-ph.CO},
 title = {{The BACCO simulation project: biased tracers in real space}},
 volume = {524},
 year = {2023}
}

@article{2103.09820,
 adsurl = {https://scixplorer.org/abs/2021JCAP...09..020H},
 archiveprefix = {arXiv},
 author = {{Hadzhiyska}, Boryana and {Garc{\'\i}a-Garc{\'\i}a}, Carlos and {Alonso}, David and {Nicola}, Andrina and {Slosar}, An{\v{z}}e},
 doi = {10.1088/1475-7516/2021/09/020},
 eid = {020},
 eprint = {2103.09820},
 journal = {\jcap},
 month = {September},
 number = {9},
 pages = {020},
 primaryclass = {astro-ph.CO},
 title = {{Hefty enhancement of cosmological constraints from the DES Y1 data using a hybrid effective field theory approach to galaxy bias}},
 volume = {2021},
 year = {2021}
}

@article{2202.07440,
 adsurl = {https://scixplorer.org/abs/2023MNRAS.518..477A},
 archiveprefix = {arXiv},
 author = {{Amon}, A. and {Robertson}, N.~C. and {Miyatake}, H. and {Heymans}, C. and {White}, M. and {DeRose}, J. and {Yuan}, S. and {Wechsler}, R.~H. and {Varga}, T.~N. and {Bocquet}, S. and {Dvornik}, A. and {More}, S. and {Ross}, A.~J. and {Hoekstra}, H. and {Alarcon}, A. and {Asgari}, M. and {Blazek}, J. and {Campos}, A. and {Chen}, R. and {Choi}, A. and {Crocce}, M. and {Diehl}, H.~T. and {Doux}, C. and {Eckert}, K. and {Elvin-Poole}, J. and {Everett}, S. and {Fert{\'e}}, A. and {Gatti}, M. and {Giannini}, G. and {Gruen}, D. and {Gruendl}, R.~A. and {Hartley}, W.~G. and {Herner}, K. and {Hildebrandt}, H. and {Huang}, S. and {Huff}, E.~M. and {Joachimi}, B. and {Lee}, S. and {MacCrann}, N. and {Myles}, J. and {Navarro-Alsina}, A. and {Nishimichi}, T. and {Prat}, J. and {Secco}, L.~F. and {Sevilla-Noarbe}, I. and {Sheldon}, E. and {Shin}, T. and {Tr{\"o}ster}, T. and {Troxel}, M.~A. and {Tutusaus}, I. and {Wright}, A.~H. and {Yin}, B. and {Aguena}, M. and {Allam}, S. and {Annis}, J. and {Bacon}, D. and {Bilicki}, M. and {Brooks}, D. and {Burke}, D.~L. and {Carnero Rosell}, A. and {Carretero}, J. and {Castander}, F.~J. and {Cawthon}, R. and {Costanzi}, M. and {da Costa}, L.~N. and {Pereira}, M.~E.~S. and {de Jong}, J. and {De Vicente}, J. and {Desai}, S. and {Dietrich}, J.~P. and {Doel}, P. and {Ferrero}, I. and {Frieman}, J. and {Garc{\'\i}a-Bellido}, J. and {Gerdes}, D.~W. and {Gschwend}, J. and {Gutierrez}, G. and {Hinton}, S.~R. and {Hollowood}, D.~L. and {Honscheid}, K. and {Huterer}, D. and {Kannawadi}, A. and {Kuehn}, K. and {Kuropatkin}, N. and {Lahav}, O. and {Lima}, M. and {Maia}, M.~A.~G. and {Marshall}, J.~L. and {Menanteau}, F. and {Miquel}, R. and {Mohr}, J.~J. and {Morgan}, R. and {Muir}, J. and {Paz-Chinch{\'o}n}, F. and {Pieres}, A. and {Plazas Malag{\'o}n}, A.~A. and {Porredon}, A. and {Rodriguez-Monroy}, M. and {Roodman}, A. and {Sanchez}, E. and {Serrano}, S. and {Shan}, H. and {Suchyta}, E. and {Swanson}, M.~E.~C. and {Tarle}, G. and {Thomas}, D. and {To}, C. and {Zhang}, Y.},
 doi = {10.1093/mnras/stac2938},
 eprint = {2202.07440},
 journal = {\mnras},
 month = {January},
 number = {1},
 pages = {477-503},
 primaryclass = {astro-ph.CO},
 title = {{Consistent lensing and clustering in a low-S$_{8}$ Universe with BOSS, DES Year 3, HSC Year 1, and KiDS-1000}},
 volume = {518},
 year = {2023}
}

@article{2309.16323,
 adsurl = {https://scixplorer.org/abs/2024PhRvD.109f3513C},
 archiveprefix = {arXiv},
 author = {{Chen}, Ziyang and {Jamieson}, Drew and {Komatsu}, Eiichiro and {Bose}, Sownak and {Dolag}, Klaus and {Hadzhiyska}, Boryana and {Hern{\'a}ndez-Aguayo}, C{\'e}sar and {Hernquist}, Lars and {Kannan}, Rahul and {Pakmor}, R{\"u}diger and {Springel}, Volker},
 doi = {10.1103/PhysRevD.109.063513},
 eid = {063513},
 eprint = {2309.16323},
 journal = {\prd},
 month = {March},
 number = {6},
 pages = {063513},
 primaryclass = {astro-ph.CO},
 title = {{Statistics of thermal gas pressure as a probe of cosmology and galaxy formation}},
 volume = {109},
 year = {2024}
}

@article{2406.01672,
 adsurl = {https://scixplorer.org/abs/2024A&A...690A.188A},
 archiveprefix = {arXiv},
 author = {{Aric{\`o}}, Giovanni and {Angulo}, Raul E.},
 doi = {10.1051/0004-6361/202451055},
 eid = {A188},
 eprint = {2406.01672},
 journal = {\aap},
 month = {October},
 pages = {A188},
 primaryclass = {astro-ph.CO},
 title = {{Baryonification extended to thermal Sunyaev Zel'dovich}},
 volume = {690},
 year = {2024}
}

@article{2603.04269,
 adsurl = {https://scixplorer.org/abs/2026arXiv260304269L},
 archiveprefix = {arXiv},
 author = {{La Posta}, Adrien and {Alonso}, David and {Garc{\'\i}a-Garc{\'\i}a}, Carlos and {Maleubre}, Sara},
 doi = {10.48550/arXiv.2603.04269},
 eid = {arXiv:2603.04269},
 eprint = {2603.04269},
 journal = {arXiv e-prints},
 month = {March},
 pages = {arXiv:2603.04269},
 primaryclass = {astro-ph.CO},
 title = {{Joint tomographic measurement of thermal Sunyaev Zeldovich and the cosmic infrared background}},
 year = {2026}
}

@article{2605.11083,
 adsurl = {https://scixplorer.org/abs/2026arXiv260511083S},
 archiveprefix = {arXiv},
 author = {{Salcido}, Jaime and {Yang}, Tianyi and {McCarthy}, Ian G. and {Costello}, Emily E. and {Conley}, Jonah T. and {Elbers}, Willem and {Frenk}, Carlos S. and {Schaller}, Matthieu and {Schaye}, Joop and {Upadhye}, Amol and {van Daalen}, Marcel P. and {Vandenbroucke}, Bert},
 doi = {10.48550/arXiv.2605.11083},
 eid = {arXiv:2605.11083},
 eprint = {2605.11083},
 journal = {arXiv e-prints},
 month = {May},
 pages = {arXiv:2605.11083},
 primaryclass = {astro-ph.CO},
 title = {{FLAMINGO: The thermal history of the Universe from tSZ effect cross-correlations and its dependencies on cosmology and baryon physics}},
 year = {2026}
}

@article{2607.09571,
 adsurl = {https://scixplorer.org/abs/2026arXiv260709571P},
 archiveprefix = {arXiv},
 author = {{Pellejero Ib{\'a}{\~n}ez}, Marcos and {Alonso}, David and {Peacock}, John A. and {Zennaro}, Matteo and {Brieden}, Samuel},
 doi = {10.48550/arXiv.2607.09571},
 eid = {arXiv:2607.09571},
 eprint = {2607.09571},
 journal = {arXiv e-prints},
 month = {July},
 pages = {arXiv:2607.09571},
 primaryclass = {astro-ph.CO},
 title = {{CHEFT: A Hybrid Effective Field Theory halo model}},
 year = {2026}
}

@article{2608.03235,
 adsurl = {https://scixplorer.org/abs/2026arXiv260803235E},
 archiveprefix = {arXiv},
 author = {{Ebina}, Haruki and {White}, Martin},
 doi = {10.48550/arXiv.2608.03235},
 eid = {arXiv:2608.03235},
 eprint = {2608.03235},
 journal = {arXiv e-prints},
 month = {August},
 pages = {arXiv:2608.03235},
 primaryclass = {astro-ph.CO},
 title = {{The One-Loop Power Spectrum of Fast Radio Burst Dispersion Measures}},
 year = {2026}
}

@article{2609.31774,
 adsurl = {https://scixplorer.org/abs/2026arXiv260931774W},
 archiveprefix = {arXiv},
 author = {{Wayland}, Amy and {La Posta}, Adrien and {Alonso}, David and {Jego}, Baptiste and {B{\'e}thermin}, Matthieu},
 doi = {10.48550/arXiv.2609.31774},
 eid = {arXiv:2609.31774},
 eprint = {2609.31774},
 journal = {arXiv e-prints},
 month = {September},
 pages = {arXiv:2609.31774},
 primaryclass = {astro-ph.CO},
 title = {{Joint measurements of thermal Sunyaev-Zel'dovich and cosmic infrared background cross-correlations with cosmic shear}},
 year = {2026}
}

@article{2611.18512,
 adsurl = {https://scixplorer.org/abs/2026arXiv261118512E},
 archiveprefix = {arXiv},
 author = {{Ebina}, Haruki and {White}, Martin},
 doi = {10.48550/arXiv.2611.18512},
 eid = {arXiv:2611.18512},
 eprint = {2611.18512},
 journal = {arXiv e-prints},
 month = {November},
 pages = {arXiv:2611.18512},
 primaryclass = {astro-ph.CO},
 title = {{Probing baryonic feedback using fast radio bursts and galaxy surveys}},
 year = {2026}
}

@article{2611.21733,
 adsurl = {https://scixplorer.org/abs/2026arXiv261121733K},
 archiveprefix = {arXiv},
 author = {{Kova{\v{c}}}, Michael and {Nicola}, Andrina and {Bucko}, Jozef and {Bian}, Siyu and {Schneider}, Aurel and {Reischke}, Robert and {Cowell}, Jessica A. and {Refregier}, Alexandre and {Giri}, Sambit K. and {Schaller}, Matthieu and {Schaye}, Joop},
 doi = {10.48550/arXiv.2611.21733},
 eid = {arXiv:2611.21733},
 eprint = {2611.21733},
 journal = {arXiv e-prints},
 month = {November},
 pages = {arXiv:2611.21733},
 primaryclass = {astro-ph.CO},
 title = {{Baryonification V: Thermal Sunyaev-Zel'dovich maps from dark-matter-only lightcones}},
 year = {2026}
}

@article{2611.31069,
 adsurl = {https://scixplorer.org/abs/2026arXiv261131069R},
 archiveprefix = {arXiv},
 author = {{Raikman}, Ryan and {Masui}, Kiyoshi and {Sullivan}, James M. and {Borrow}, Josh},
 doi = {10.48550/arXiv.2611.31069},
 eid = {arXiv:2611.31069},
 eprint = {2611.31069},
 journal = {arXiv e-prints},
 month = {November},
 pages = {arXiv:2611.31069},
 primaryclass = {astro-ph.CO},
 title = {{A hybrid effective field theory description of diffuse baryons}},
 year = {2026}
}

@article{Asgari2023,
 adsurl = {https://scixplorer.org/abs/2023OJAp....6E..39A},
 archiveprefix = {arXiv},
 author = {{Asgari}, Marika and {Mead}, Alexander J. and {Heymans}, Catherine},
 doi = {10.21105/astro.2303.08752},
 eid = {39},
 eprint = {2303.08752},
 journal = {The Open Journal of Astrophysics},
 month = {November},
 pages = {39},
 primaryclass = {astro-ph.CO},
 title = {{The halo model for cosmology: a pedagogical review}},
 volume = {6},
 year = {2023}
}

@article{astro-ph/0111367,
 adsurl = {https://scixplorer.org/abs/2002A&A...385..337T},
 archiveprefix = {arXiv},
 author = {{Teyssier}, R.},
 doi = {10.1051/0004-6361:20011817},
 eprint = {astro-ph/0111367},
 journal = {\aap},
 month = {April},
 pages = {337-364},
 primaryclass = {astro-ph},
 title = {{Cosmological hydrodynamics with adaptive mesh refinement. A new high resolution code called RAMSES}},
 volume = {385},
 year = {2002}
}

@article{Baumann2012,
 author = {Baumann, D. and Nicolis, A. and Senatore, L. and Zaldarriaga, M.},
 journal = {JCAP},
 pages = {051},
 title = {Cosmological non-linearities as an effective fluid},
 volume = {07},
 year = {2012}
}

@article{Bolliet2018,
 adsurl = {https://scixplorer.org/abs/2018MNRAS.477.4957B},
 archiveprefix = {arXiv},
 author = {{Bolliet}, Boris and {Comis}, Barbara and {Komatsu}, Eiichiro and {Mac{\'\i}as-P{\'e}rez}, Juan Francisco},
 doi = {10.1093/mnras/sty823},
 eprint = {1712.00788},
 journal = {\mnras},
 month = {July},
 number = {4},
 pages = {4957-4967},
 primaryclass = {astro-ph.CO},
 title = {{Dark energy constraints from the thermal Sunyaev-Zeldovich power spectrum}},
 volume = {477},
 year = {2018}
}

@article{Braganca2021,
 adsurl = {https://scixplorer.org/abs/2021JCAP...10..074B},
 archiveprefix = {arXiv},
 author = {{Bragan{\c{c}}a}, Diogo P.~L. and {Lewandowski}, Matthew and {Sekera}, David and {Senatore}, Leonardo and {Sgier}, Raphael},
 doi = {10.1088/1475-7516/2021/10/074},
 eid = {074},
 eprint = {2010.02929},
 journal = {\jcap},
 month = {October},
 number = {10},
 pages = {074},
 primaryclass = {astro-ph.CO},
 title = {{Baryonic effects in the Effective Field Theory of Large-Scale Structure and an analytic recipe for lensing in CMB-S4}},
 volume = {2021},
 year = {2021}
}

@article{Carrasco2012,
 author = {Carrasco, J. J. M. and Hertzberg, M. P. and Senatore, L.},
 journal = {JHEP},
 pages = {082},
 title = {The effective field theory of cosmological large scale structures},
 volume = {09},
 year = {2012}
}

@article{Chisari2019,
 author = {{Chisari}, N. E. and {Alonso}, D. and {Krause}, E. and {Leonard}, C. D. and {Bull}, P. and others},
 title = {{Core Cosmology Library: Precision Cosmological Predictions for LSST}},
 journal = {ApJS},
 year = {2019},
 volume = {242},
 number = {1},
 pages = {2},
 doi = {10.3847/1538-4365/ab1658},
 eprint = {1812.05995},
 archivePrefix = {arXiv},
 primaryClass = {astro-ph.CO}
}

@article{Colombi2009,
 author = {Colombi, S. and Jaffe, A. and Novikov, D. and Pichon, C.},
 journal = {MNRAS},
 pages = {511},
 title = {Accurate estimators of power spectra in {N}-body simulations},
 volume = {393},
 year = {2009}
}

@article{Desjacques2018,
 author = {Desjacques, V. and Jeong, D. and Schmidt, F.},
 journal = {Phys. Rep.},
 pages = {1},
 title = {Large-scale galaxy bias},
 volume = {733},
 year = {2018}
}

@article{Fang2017,
 author = {Fang, X. and Blazek, J. A. and McEwen, J. E. and Hirata, C. M.},
 journal = {JCAP},
 pages = {030},
 title = {{FAST-PT II}: an algorithm to calculate convolution integrals of general tensor quantities in cosmological perturbation theory},
 volume = {02},
 year = {2017}
}

@article{FLAMINGOdata,
 adsurl = {https://scixplorer.org/abs/2026A&C....5701159H},
 archiveprefix = {arXiv},
 author = {{Helly}, John C. and {McGibbon}, Robert J. and {Schaye}, Joop and {Schaller}, Matthieu and {McDonald}, William and {Braspenning}, Joey and {Broxterman}, Jeger C. and {Costello}, Emily E. and {Elbers}, Willem and {Forouhar Moreno}, Victor J. and {Frenk}, Carlos S. and {Jenkins}, Adrian and {Kugel}, Roi and {McCarthy}, Ian G. and {Salcido}, Jaime and {van Daalen}, Marcel P. and {Vandenbroucke}, Bert and {Yang}, Tianyi},
 doi = {10.1016/j.ascom.2026.101159},
 eid = {101159},
 eprint = {2604.24324},
 journal = {Astronomy and Computing},
 month = {October},
 pages = {101159},
 primaryclass = {astro-ph.CO},
 title = {{The FLAMINGO simulations data release}},
 volume = {57},
 year = {2026}
}

@article{ForemanMackey2013,
 adsurl = {https://scixplorer.org/abs/2013PASP..125..306F},
 archiveprefix = {arXiv},
 author = {{Foreman-Mackey}, Daniel and {Hogg}, David W. and {Lang}, Dustin and {Goodman}, Jonathan},
 doi = {10.1086/670067},
 eprint = {1202.3665},
 journal = {\pasp},
 month = {March},
 number = {925},
 pages = {306},
 primaryclass = {astro-ph.IM},
 title = {{emcee: The MCMC Hammer}},
 volume = {125},
 year = {2013}
}

@article{Hausman1978,
 author = {{Hausman}, Jerry A.},
 doi = {10.2307/1913827},
 journal = {Econometrica},
 number = {6},
 pages = {1251--1271},
 title = {{Specification Tests in Econometrics}},
 volume = {46},
 year = {1978}
}

@article{HillSherwin2013,
 adsurl = {https://scixplorer.org/abs/2013PhRvD..87b3527H},
 archiveprefix = {arXiv},
 author = {{Hill}, J. Colin and {Sherwin}, Blake D.},
 doi = {10.1103/PhysRevD.87.023527},
 eid = {023527},
 eprint = {1205.5794},
 journal = {\prd},
 month = {January},
 number = {2},
 pages = {023527},
 primaryclass = {astro-ph.CO},
 title = {{Cosmological constraints from moments of the thermal Sunyaev-Zel'dovich effect}},
 volume = {87},
 year = {2013}
}

@article{HillSpergel2014,
 adsurl = {https://scixplorer.org/abs/2014JCAP...02..030H},
 archiveprefix = {arXiv},
 author = {{Hill}, J. Colin and {Spergel}, David N.},
 doi = {10.1088/1475-7516/2014/02/030},
 eid = {030},
 eprint = {1312.4525},
 journal = {\jcap},
 month = {February},
 number = {2},
 pages = {030},
 primaryclass = {astro-ph.CO},
 title = {{Detection of thermal SZ-CMB lensing cross-correlation in Planck nominal mission data}},
 volume = {2014},
 year = {2014}
}

@article{Hojjati2017,
 adsurl = {https://scixplorer.org/abs/2017MNRAS.471.1565H},
 archiveprefix = {arXiv},
 author = {{Hojjati}, Alireza and {Tr{\"o}ster}, Tilman and {Harnois-D{\'e}raps}, Joachim and {McCarthy}, Ian G. and {van Waerbeke}, Ludovic and {Choi}, Ami and {Erben}, Thomas and {Heymans}, Catherine and {Hildebrandt}, Hendrik and {Hinshaw}, Gary and {Ma}, Yin-Zhe and {Miller}, Lance and {Viola}, Massimo and {Tanimura}, Hideki},
 doi = {10.1093/mnras/stx1659},
 eprint = {1608.07581},
 journal = {\mnras},
 month = {October},
 number = {2},
 pages = {1565-1580},
 primaryclass = {astro-ph.CO},
 title = {{Cross-correlating Planck tSZ with RCSLenS weak lensing: implications for cosmology and AGN feedback}},
 volume = {471},
 year = {2017}
}

@article{Hurier2015,
 adsurl = {https://scixplorer.org/abs/2015A&A...576A..90H},
 archiveprefix = {arXiv},
 author = {{Hurier}, G. and {Douspis}, M. and {Aghanim}, N. and {Pointecouteau}, E. and {Diego}, J.~M. and {Macias-Perez}, J.~F.},
 doi = {10.1051/0004-6361/201425555},
 eid = {A90},
 eprint = {1701.09018},
 journal = {\aap},
 month = {April},
 pages = {A90},
 primaryclass = {astro-ph.CO},
 title = {{Cosmological constraints from the observed angular cross-power spectrum between Sunyaev-Zel'dovich and X-ray surveys}},
 volume = {576},
 year = {2015}
}

@article{Jing2005,
 author = {Jing, Y. P.},
 journal = {ApJ},
 pages = {559},
 title = {Correcting for the alias effect when measuring the power spectrum using a fast {F}ourier transform},
 volume = {620},
 year = {2005}
}

@article{KomatsuSeljak2002,
 adsurl = {https://scixplorer.org/abs/2002MNRAS.336.1256K},
 archiveprefix = {arXiv},
 author = {{Komatsu}, E. and {Seljak}, U.},
 doi = {10.1046/j.1365-8711.2002.05889.x},
 eprint = {astro-ph/0205468},
 journal = {\mnras},
 month = {November},
 number = {4},
 pages = {1256-1270},
 primaryclass = {astro-ph},
 title = {{The Sunyaev-Zel'dovich angular power spectrum as a probe of cosmological parameters}},
 volume = {336},
 year = {2002}
}

@article{Kugel2023,
 author = {Kugel, R. and others},
 journal = {MNRAS},
 pages = {6103},
 title = {{FLAMINGO}: calibrating large cosmological hydrodynamical simulations with machine learning},
 volume = {526},
 year = {2023}
}

@article{LaPosta2024,
 adsurl = {https://scixplorer.org/abs/2025PhRvD.112d3525L},
 archiveprefix = {arXiv},
 author = {{La Posta}, Adrien and {Alonso}, David and {Chisari}, Nora Elisa and {Ferreira}, Tassia and {Garc{\'\i}a-Garc{\'\i}a}, Carlos},
 doi = {10.1103/m77z-w7pl},
 eid = {043525},
 eprint = {2412.12081},
 journal = {\prd},
 month = {August},
 number = {4},
 pages = {043525},
 primaryclass = {astro-ph.CO},
 title = {{Insights on gas thermodynamics from the combination of x-ray and thermal Sunyaev-Zel'dovich data cross correlated with cosmic shear}},
 volume = {112},
 year = {2025}
}

@article{Lewandowski2015,
 adsurl = {https://scixplorer.org/abs/2015JCAP...05..019L},
 archiveprefix = {arXiv},
 author = {{Lewandowski}, Matthew and {Perko}, Ashley and {Senatore}, Leonardo},
 doi = {10.1088/1475-7516/2015/05/019},
 eprint = {1412.5049},
 journal = {\jcap},
 month = {May},
 number = {5},
 pages = {019-019},
 primaryclass = {astro-ph.CO},
 title = {{Analytic prediction of baryonic effects from the EFT of large scale structures}},
 volume = {2015},
 year = {2015}
}

@article{Maleubre2026,
 author = {{Maleubre}, Sara and {Zennaro}, Matteo and {Alonso}, David and {McCarthy}, Ian G. and {Schaller}, Matthieu and {Schaye}, Joop},
 journal = {MNRAS},
 number = {2},
 pages = {staf2125},
 title = {{The impact of galaxy bias on cross-correlation tomography}},
 volume = {545},
 year = {2026}
}

@article{McCarthy2017,
 adsurl = {https://scixplorer.org/abs/2017MNRAS.465.2936M},
 archiveprefix = {arXiv},
 author = {{McCarthy}, Ian G. and {Schaye}, Joop and {Bird}, Simeon and {Le Brun}, Amandine M.~C.},
 doi = {10.1093/mnras/stw2792},
 eprint = {1603.02702},
 journal = {\mnras},
 month = {March},
 number = {3},
 pages = {2936-2965},
 primaryclass = {astro-ph.CO},
 title = {{The BAHAMAS project: calibrated hydrodynamical simulations for large-scale structure cosmology}},
 volume = {465},
 year = {2017}
}

@article{McDonald2009,
 author = {McDonald, P. and Roy, A.},
 journal = {JCAP},
 pages = {020},
 title = {Clustering of dark matter tracers: generalizing bias for the coming era of precision {LSS}},
 volume = {08},
 year = {2009}
}

@article{McEwen2016,
 author = {McEwen, J. E. and Fang, X. and Hirata, C. M. and Blazek, J. A.},
 journal = {JCAP},
 pages = {015},
 title = {{FAST-PT}: a novel algorithm to calculate convolution integrals in cosmological perturbation theory},
 volume = {09},
 year = {2016}
}

@article{MeadVerde2021,
 adsurl = {https://scixplorer.org/abs/2021MNRAS.503.3095M},
 archiveprefix = {arXiv},
 author = {{Mead}, A.~J. and {Verde}, L.},
 doi = {10.1093/mnras/stab748},
 eprint = {2011.08858},
 journal = {\mnras},
 month = {May},
 number = {2},
 pages = {3095-3111},
 primaryclass = {astro-ph.CO},
 title = {{Including beyond-linear halo bias in halo models}},
 volume = {503},
 year = {2021}
}

@article{Pandey2019,
 author = {Pandey, S. and others},
 journal = {Phys. Rev. D},
 pages = {063519},
 title = {Constraints on the redshift evolution of astrophysical feedback with {Sunyaev-Zel'dovich} effect cross-correlations},
 volume = {100},
 year = {2019}
}

@book{Peebles1980,
 author = {Peebles, P. J. E.},
 publisher = {Princeton University Press},
 title = {The Large-Scale Structure of the Universe},
 year = {1980}
}

@article{Perko2016,
 adsurl = {https://scixplorer.org/abs/2016arXiv161009321P},
 archiveprefix = {arXiv},
 author = {{Perko}, Ashley and {Senatore}, Leonardo and {Jennings}, Elise and {Wechsler}, Risa H.},
 doi = {10.48550/arXiv.1610.09321},
 eid = {arXiv:1610.09321},
 eprint = {1610.09321},
 journal = {arXiv e-prints},
 month = {October},
 pages = {arXiv:1610.09321},
 primaryclass = {astro-ph.CO},
 title = {{Biased Tracers in Redshift Space in the EFT of Large-Scale Structure}},
 year = {2016}
}

@article{Planck2015_XXII,
 adsurl = {https://scixplorer.org/abs/2016A&A...594A..22P},
 archiveprefix = {arXiv},
 author = {{Planck Collaboration} and {Aghanim}, N. and {Arnaud}, M. and {Ashdown}, M. and {Aumont}, J. and {Baccigalupi}, C. and {Banday}, A.~J. and {Barreiro}, R.~B. and {Bartlett}, J.~G. and {Bartolo}, N. and {Battaner}, E. and {Battye}, R. and {Benabed}, K. and {Beno{\^\i}t}, A. and {Benoit-L{\'e}vy}, A. and {Bernard}, J.-P. and {Bersanelli}, M. and {Bielewicz}, P. and {Bock}, J.~J. and {Bonaldi}, A. and {Bonavera}, L. and {Bond}, J.~R. and {Borrill}, J. and {Bouchet}, F.~R. and {Burigana}, C. and {Butler}, R.~C. and {Calabrese}, E. and {Cardoso}, J.-F. and {Catalano}, A. and {Challinor}, A. and {Chiang}, H.~C. and {Christensen}, P.~R. and {Churazov}, E. and {Clements}, D.~L. and {Colombo}, L.~P.~L. and {Combet}, C. and {Comis}, B. and {Coulais}, A. and {Crill}, B.~P. and {Curto}, A. and {Cuttaia}, F. and {Danese}, L. and {Davies}, R.~D. and {Davis}, R.~J. and {de Bernardis}, P. and {de Rosa}, A. and {de Zotti}, G. and {Delabrouille}, J. and {D{\'e}sert}, F.-X. and {Dickinson}, C. and {Diego}, J.~M. and {Dolag}, K. and {Dole}, H. and {Donzelli}, S. and {Dor{\'e}}, O. and {Douspis}, M. and {Ducout}, A. and {Dupac}, X. and {Efstathiou}, G. and {Elsner}, F. and {En{\ss}lin}, T.~A. and {Eriksen}, H.~K. and {Fergusson}, J. and {Finelli}, F. and {Forni}, O. and {Frailis}, M. and {Fraisse}, A.~A. and {Franceschi}, E. and {Frejsel}, A. and {Galeotta}, S. and {Galli}, S. and {Ganga}, K. and {G{\'e}nova-Santos}, R.~T. and {Giard}, M. and {Gonz{\'a}lez-Nuevo}, J. and {G{\'o}rski}, K.~M. and {Gregorio}, A. and {Gruppuso}, A. and {Gudmundsson}, J.~E. and {Hansen}, F.~K. and {Harrison}, D.~L. and {Henrot-Versill{\'e}}, S. and {Hern{\'a}ndez-Monteagudo}, C. and {Herranz}, D. and {Hildebrandt}, S.~R. and {Hivon}, E. and {Holmes}, W.~A. and {Hornstrup}, A. and {Huffenberger}, K.~M. and {Hurier}, G. and {Jaffe}, A.~H. and {Jones}, W.~C. and {Juvela}, M. and {Keih{\"a}nen}, E. and {Keskitalo}, R. and {Kneissl}, R. and {Knoche}, J. and {Kunz}, M. and {Kurki-Suonio}, H. and {Lacasa}, F. and {Lagache}, G. and {L{\"a}hteenm{\"a}ki}, A. and {Lamarre}, J.-M. and {Lasenby}, A. and {Lattanzi}, M. and {Leonardi}, R. and {Lesgourgues}, J. and {Levrier}, F. and {Liguori}, M. and {Lilje}, P.~B. and {Linden-V{\o}rnle}, M. and {L{\'o}pez-Caniego}, M. and {Mac{\'\i}as-P{\'e}rez}, J.~F. and {Maffei}, B. and {Maggio}, G. and {Maino}, D. and {Mandolesi}, N. and {Mangilli}, A. and {Maris}, M. and {Martin}, P.~G. and {Mart{\'\i}nez-Gonz{\'a}lez}, E. and {Masi}, S. and {Matarrese}, S. and {Melchiorri}, A. and {Melin}, J.-B. and {Migliaccio}, M. and {Miville-Desch{\^e}nes}, M.-A. and {Moneti}, A. and {Montier}, L. and {Morgante}, G. and {Mortlock}, D. and {Munshi}, D. and {Murphy}, J.~A. and {Naselsky}, P. and {Nati}, F. and {Natoli}, P. and {Noviello}, F. and {Novikov}, D. and {Novikov}, I. and {Paci}, F. and {Pagano}, L. and {Pajot}, F. and {Paoletti}, D. and {Pasian}, F. and {Patanchon}, G. and {Perdereau}, O. and {Perotto}, L. and {Pettorino}, V. and {Piacentini}, F. and {Piat}, M. and {Pierpaoli}, E. and {Pietrobon}, D. and {Plaszczynski}, S. and {Pointecouteau}, E. and {Polenta}, G. and {Ponthieu}, N. and {Pratt}, G.~W. and {Prunet}, S. and {Puget}, J.-L. and {Rachen}, J.~P. and {Reinecke}, M. and {Remazeilles}, M. and {Renault}, C. and {Renzi}, A. and {Ristorcelli}, I. and {Rocha}, G. and {Rossetti}, M. and {Roudier}, G. and {Rubi{\~n}o-Mart{\'\i}n}, J.~A. and {Rusholme}, B. and {Sandri}, M. and {Santos}, D. and {Sauv{\'e}}, A. and {Savelainen}, M. and {Savini}, G. and {Scott}, D. and {Spencer}, L.~D. and {Stolyarov}, V. and {Stompor}, R. and {Sunyaev}, R. and {Sutton}, D. and {Suur-Uski}, A.-S. and {Sygnet}, J.-F. and {Tauber}, J.~A. and {Terenzi}, L. and {Toffolatti}, L. and {Tomasi}, M. and {Tramonte}, D. and {Tristram}, M. and {Tucci}, M. and {Tuovinen}, J. and {Valenziano}, L. and {Valiviita}, J. and {Van Tent}, B. and {Vielva}, P. and {Villa}, F. and {Wade}, L.~A. and {Wandelt}, B.~D. and {Wehus}, I.~K. and {Yvon}, D.},
 doi = {10.1051/0004-6361/201525826},
 eid = {A22},
 eprint = {1502.01596},
 journal = {\aap},
 month = {September},
 pages = {A22},
 primaryclass = {astro-ph.CO},
 title = {{Planck 2015 results. XXII. A map of the thermal Sunyaev-Zeldovich effect}},
 volume = {594},
 year = {2016}
}

@article{Planck2015_XXIV,
 adsurl = {https://scixplorer.org/abs/2016A&A...594A..24P},
 archiveprefix = {arXiv},
 author = {{Planck Collaboration} and {Ade}, P.~A.~R. and {Aghanim}, N. and {Arnaud}, M. and {Ashdown}, M. and {Aumont}, J. and {Baccigalupi}, C. and {Banday}, A.~J. and {Barreiro}, R.~B. and {Bartlett}, J.~G. and {Bartolo}, N. and {Battaner}, E. and {Battye}, R. and {Benabed}, K. and {Beno{\^\i}t}, A. and {Benoit-L{\'e}vy}, A. and {Bernard}, J.-P. and {Bersanelli}, M. and {Bielewicz}, P. and {Bock}, J.~J. and {Bonaldi}, A. and {Bonavera}, L. and {Bond}, J.~R. and {Borrill}, J. and {Bouchet}, F.~R. and {Bucher}, M. and {Burigana}, C. and {Butler}, R.~C. and {Calabrese}, E. and {Cardoso}, J.-F. and {Catalano}, A. and {Challinor}, A. and {Chamballu}, A. and {Chary}, R.-R. and {Chiang}, H.~C. and {Christensen}, P.~R. and {Church}, S. and {Clements}, D.~L. and {Colombi}, S. and {Colombo}, L.~P.~L. and {Combet}, C. and {Comis}, B. and {Couchot}, F. and {Coulais}, A. and {Crill}, B.~P. and {Curto}, A. and {Cuttaia}, F. and {Danese}, L. and {Davies}, R.~D. and {Davis}, R.~J. and {de Bernardis}, P. and {de Rosa}, A. and {de Zotti}, G. and {Delabrouille}, J. and {D{\'e}sert}, F.-X. and {Diego}, J.~M. and {Dolag}, K. and {Dole}, H. and {Donzelli}, S. and {Dor{\'e}}, O. and {Douspis}, M. and {Ducout}, A. and {Dupac}, X. and {Efstathiou}, G. and {Elsner}, F. and {En{\ss}lin}, T.~A. and {Eriksen}, H.~K. and {Falgarone}, E. and {Fergusson}, J. and {Finelli}, F. and {Forni}, O. and {Frailis}, M. and {Fraisse}, A.~A. and {Franceschi}, E. and {Frejsel}, A. and {Galeotta}, S. and {Galli}, S. and {Ganga}, K. and {Giard}, M. and {Giraud-H{\'e}raud}, Y. and {Gjerl{\o}w}, E. and {Gonz{\'a}lez-Nuevo}, J. and {G{\'o}rski}, K.~M. and {Gratton}, S. and {Gregorio}, A. and {Gruppuso}, A. and {Gudmundsson}, J.~E. and {Hansen}, F.~K. and {Hanson}, D. and {Harrison}, D.~L. and {Henrot-Versill{\'e}}, S. and {Hern{\'a}ndez-Monteagudo}, C. and {Herranz}, D. and {Hildebrandt}, S.~R. and {Hivon}, E. and {Hobson}, M. and {Holmes}, W.~A. and {Hornstrup}, A. and {Hovest}, W. and {Huffenberger}, K.~M. and {Hurier}, G. and {Jaffe}, A.~H. and {Jaffe}, T.~R. and {Jones}, W.~C. and {Juvela}, M. and {Keih{\"a}nen}, E. and {Keskitalo}, R. and {Kisner}, T.~S. and {Kneissl}, R. and {Knoche}, J. and {Kunz}, M. and {Kurki-Suonio}, H. and {Lagache}, G. and {L{\"a}hteenm{\"a}ki}, A. and {Lamarre}, J.-M. and {Lasenby}, A. and {Lattanzi}, M. and {Lawrence}, C.~R. and {Leonardi}, R. and {Lesgourgues}, J. and {Levrier}, F. and {Liguori}, M. and {Lilje}, P.~B. and {Linden-V{\o}rnle}, M. and {L{\'o}pez-Caniego}, M. and {Lubin}, P.~M. and {Mac{\'\i}as-P{\'e}rez}, J.~F. and {Maggio}, G. and {Maino}, D. and {Mandolesi}, N. and {Mangilli}, A. and {Maris}, M. and {Martin}, P.~G. and {Mart{\'\i}nez-Gonz{\'a}lez}, E. and {Masi}, S. and {Matarrese}, S. and {McGehee}, P. and {Meinhold}, P.~R. and {Melchiorri}, A. and {Melin}, J.-B. and {Mendes}, L. and {Mennella}, A. and {Migliaccio}, M. and {Mitra}, S. and {Miville-Desch{\^e}nes}, M.-A. and {Moneti}, A. and {Montier}, L. and {Morgante}, G. and {Mortlock}, D. and {Moss}, A. and {Munshi}, D. and {Murphy}, J.~A. and {Naselsky}, P. and {Nati}, F. and {Natoli}, P. and {Netterfield}, C.~B. and {N{\o}rgaard-Nielsen}, H.~U. and {Noviello}, F. and {Novikov}, D. and {Novikov}, I. and {Oxborrow}, C.~A. and {Paci}, F. and {Pagano}, L. and {Pajot}, F. and {Paoletti}, D. and {Partridge}, B. and {Pasian}, F. and {Patanchon}, G. and {Pearson}, T.~J. and {Perdereau}, O. and {Perotto}, L. and {Perrotta}, F. and {Pettorino}, V. and {Piacentini}, F. and {Piat}, M. and {Pierpaoli}, E. and {Pietrobon}, D. and {Plaszczynski}, S. and {Pointecouteau}, E. and {Polenta}, G. and {Popa}, L. and {Pratt}, G.~W. and {Pr{\'e}zeau}, G. and {Prunet}, S. and {Puget}, J.-L. and {Rachen}, J.~P. and {Rebolo}, R. and {Reinecke}, M. and {Remazeilles}, M. and {Renault}, C. and {Renzi}, A. and {Ristorcelli}, I. and {Rocha}, G. and {Roman}, M. and {Rosset}, C. and {Rossetti}, M. and {Roudier}, G. and {Rubi{\~n}o-Mart{\'\i}n}, J.~A. and {Rusholme}, B. and {Sandri}, M.},
 doi = {10.1051/0004-6361/201525833},
 eid = {A24},
 eprint = {1502.01597},
 journal = {\aap},
 month = {September},
 pages = {A24},
 primaryclass = {astro-ph.CO},
 title = {{Planck 2015 results. XXIV. Cosmology from Sunyaev-Zeldovich cluster counts}},
 volume = {594},
 year = {2016}
}

@article{Schaller2024,
 author = {Schaller, M. and others},
 journal = {MNRAS},
 pages = {2378},
 title = {{Swift}: a modern highly parallel gravity and smoothed particle hydrodynamics solver for astrophysical and cosmological applications},
 volume = {530},
 year = {2024}
}

@article{Schaller2025,
 adsurl = {https://scixplorer.org/abs/2025MNRAS.539.1337S},
 archiveprefix = {arXiv},
 author = {{Schaller}, Matthieu and {Schaye}, Joop and {Kugel}, Roi and {Broxterman}, Jeger C. and {van Daalen}, Marcel P.},
 doi = {10.1093/mnras/staf569},
 eprint = {2410.17109},
 journal = {\mnras},
 month = {May},
 number = {2},
 pages = {1337-1351},
 primaryclass = {astro-ph.CO},
 title = {{The FLAMINGO project: baryon effects on the matter power spectrum}},
 volume = {539},
 year = {2025}
}

@article{Schaye2023,
 author = {Schaye, J. and others},
 journal = {MNRAS},
 pages = {4978},
 title = {The {FLAMINGO} project: cosmological hydrodynamical simulations for large-scale structure and galaxy cluster surveys},
 volume = {526},
 year = {2023}
}

@article{ShojiKomatsu2009,
 adsurl = {https://scixplorer.org/abs/2009ApJ...700..705S},
 archiveprefix = {arXiv},
 author = {{Shoji}, Masatoshi and {Komatsu}, Eiichiro},
 doi = {10.1088/0004-637X/700/1/705},
 eprint = {0903.2669},
 journal = {\apj},
 month = {July},
 number = {1},
 pages = {705-719},
 primaryclass = {astro-ph.CO},
 title = {{Third-Order Perturbation Theory with Nonlinear Pressure}},
 volume = {700},
 year = {2009}
}

@article{SZ1972,
 author = {Sunyaev, R. A. and Zeldovich, Ya. B.},
 journal = {Comments on Astrophysics and Space Physics},
 pages = {173},
 title = {The Observations of Relic Radiation as a Test of the Nature of X-Ray Radiation from the Clusters of Galaxies},
 volume = {4},
 year = {1972}
}

@article{Troster2022,
 adsurl = {https://scixplorer.org/abs/2022A&A...660A..27T},
 archiveprefix = {arXiv},
 author = {{Tr{\"o}ster}, Tilman and {Mead}, Alexander J. and {Heymans}, Catherine and {Yan}, Ziang and {Alonso}, David and {Asgari}, Marika and {Bilicki}, Maciej and {Dvornik}, Andrej and {Hildebrandt}, Hendrik and {Joachimi}, Benjamin and {Kannawadi}, Arun and {Kuijken}, Konrad and {Schneider}, Peter and {Shan}, Huan Yuan and {van Waerbeke}, Ludovic and {Wright}, Angus H.},
 doi = {10.1051/0004-6361/202142197},
 eid = {A27},
 eprint = {2109.04458},
 journal = {\aap},
 month = {April},
 pages = {A27},
 primaryclass = {astro-ph.CO},
 title = {{Joint constraints on cosmology and the impact of baryon feedback: Combining KiDS-1000 lensing with the thermal Sunyaev-Zeldovich effect from Planck and ACT}},
 volume = {660},
 year = {2022}
}

@article{vanDaalen2020,
 adsurl = {https://scixplorer.org/abs/2020MNRAS.491.2424V},
 archiveprefix = {arXiv},
 author = {{van Daalen}, Marcel P. and {McCarthy}, Ian G. and {Schaye}, Joop},
 doi = {10.1093/mnras/stz3199},
 eprint = {1906.00968},
 journal = {\mnras},
 month = {January},
 number = {2},
 pages = {2424-2446},
 primaryclass = {astro-ph.CO},
 title = {{Exploring the effects of galaxy formation on matter clustering through a library of simulation power spectra}},
 volume = {491},
 year = {2020}
}

@article{VanWaerbeke2014,
 adsurl = {https://scixplorer.org/abs/2014PhRvD..89b3508V},
 archiveprefix = {arXiv},
 author = {{Van Waerbeke}, Ludovic and {Hinshaw}, Gary and {Murray}, Norman},
 doi = {10.1103/PhysRevD.89.023508},
 eid = {023508},
 eprint = {1310.5721},
 journal = {\prd},
 month = {January},
 number = {2},
 pages = {023508},
 primaryclass = {astro-ph.CO},
 title = {{Detection of warm and diffuse baryons in large scale structure from the cross correlation of gravitational lensing and the thermal Sunyaev-Zeldovich effect}},
 volume = {89},
 year = {2014}
}

@article{Vikram2017,
 author = {Vikram, V. and Lidz, A. and Jain, B.},
 journal = {MNRAS},
 pages = {2315},
 title = {A measurement of the galaxy group-thermal {Sunyaev-Zel'dovich} effect cross-correlation function},
 volume = {467},
 year = {2017}
}

@article{Wilks1938,
 author = {Wilks, S. S.},
 journal = {Ann. Math. Stat.},
 pages = {60},
 title = {The large-sample distribution of the likelihood ratio for testing composite hypotheses},
 volume = {9},
 year = {1938}
}

@article{Yan2021,
 adsurl = {https://scixplorer.org/abs/2021A&A...651A..76Y},
 archiveprefix = {arXiv},
 author = {{Yan}, Ziang and {van Waerbeke}, Ludovic and {Tr{\"o}ster}, Tilman and {Wright}, Angus H. and {Alonso}, David and {Asgari}, Marika and {Bilicki}, Maciej and {Erben}, Thomas and {Gu}, Shiming and {Heymans}, Catherine and {Hildebrandt}, Hendrik and {Hinshaw}, Gary and {Koukoufilippas}, Nick and {Kannawadi}, Arun and {Kuijken}, Konrad and {Mead}, Alexander and {Shan}, HuanYuan},
 doi = {10.1051/0004-6361/202140568},
 eid = {A76},
 eprint = {2102.07701},
 journal = {\aap},
 month = {July},
 pages = {A76},
 primaryclass = {astro-ph.CO},
 title = {{Probing galaxy bias and intergalactic gas pressure with KiDS Galaxies-tSZ-CMB lensing cross-correlations}},
 volume = {651},
 year = {2021}
}

\appendix

\section{Mode counts in folded bins}
\label{app:modes}
In a periodic box of side $L$ the allowed wavevectors are $\mathbf{k}=k_F\mathbf{n}$ with $\mathbf{n}\in\mathbb{Z}^3$. Folding by 4 maps $\delta(\mathbf{x})\to\delta_f(\mathbf{x})=\sum_{\mathbf{a}\in\{0..3\}^3}\delta(\mathbf{x}+\mathbf{a}L/4)$. Substituting the Fourier series, each mode acquires the factor $\prod_j\sum_{a=0}^{3}(i^{n_j})^a$, which equals 4 if $n_j$ is a multiple of 4 and 0 otherwise. The folded field therefore contains only the modes on the lattice $4k_F\mathbb{Z}^3$, and a shell of given width contains $4^3=64$ times fewer modes than on the full lattice. We compute $N_k$ for each bin as the exact number of lattice vectors with $|\mathbf{n}|\in[m-\frac12,m+\frac12)$, where $m=k/(fk_F)$ and $f$ is the folding factor of that bin, read off the bin spacing (1 up to $90k_F$, then 4, 16, \dots). The smooth formula $N_k=4\pi k^2\Delta k/k_F^3$ is also 15--35 per cent off for $k\lesssim5k_F$.

\begin{figure*}
\centering
\includegraphics[width=0.85\textwidth]{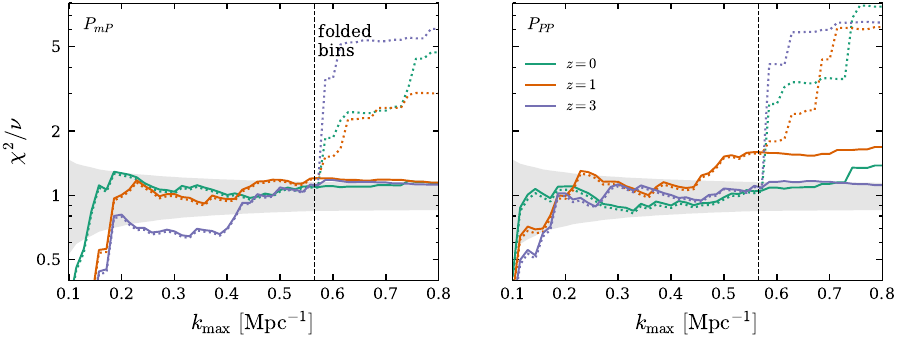}
\caption{Reduced $\chi^2$ of free one-loop fits to $\Pmp$ (left) and $\Ppp$ (right) as a function of $\kmax$. Dotted: mode counts assuming the full box for all bins. Solid: exact counts on the folded lattices. The vertical line marks the start of the folded bins; the grey band is $1\pm\sqrt{2/\nu}$ at $z=0$.}
\label{fig:chi2}
\end{figure*}

Figure~\ref{fig:chi2} shows $\chi^2/\nu$ for fits to each spectrum separately, with all one-loop coefficients free. We consider the simple goodness-of-fit rule mentioned in Section~\ref{sssec:meth.break.tests}, which places the breakdown at the first $\kmax$ where $\chi^2/\nu>1+\sqrt{2/\nu}$. With mode counts computed as if every bin were measured on the full box, $\chi^2/\nu$ of $\Pmp$ jumps at $k=0.5655\Mpci$ at every redshift, so that the rule places its breakdown at $\simeq0.59\Mpci$ at five of the seven redshifts. The bin-to-bin scatter of the data shows that this is in fact an error-bar artefact: above the switch the scatter is 7--11 times the quoted errors, and 0.9--1.4 times the errors from exact lattice counts. With exact counts the jump disappears. The rule then misses the breakdown scales found in Section~\ref{sec:results} in both directions. For $\Pmp$, $\chi^2/\nu$ stays close to unity well beyond them: the threshold is first crossed at 0.74, 0.56, 0.49 and $0.59\Mpci$ at $z=0$, 0.5, 1 and 3, and not at all for $1.5\le z\le2.5$. For $\Ppp$ the rule instead fires early, at 0.20--$0.23\Mpci$ for $1\le z\le2$, where the consistency test passes. The rule is also unreliable statistically: applied to pure noise with the same binning, it signals a breakdown somewhere in $0.1<\kmax<0.8$ in 46 per cent of realisations.

\end{document}